\documentclass[11pt]{article}
\usepackage[T1]{fontenc}
\usepackage[utf8]{inputenc}
\usepackage[letterpaper,hmargin=0.88in,vmargin=0.79in]{geometry}
\usepackage{amsmath,graphicx,booktabs,placeins}
\usepackage[hidelinks]{hyperref}
\title{Nuclear-model sensitivity of Xenon-normalized Tungsten rates: An LZ-inspired benchmark for inelastic dark matter}
\author{Leila Kalhor\thanks{E-mail:\texttt{l\_kalhor@ipm.ir}.}\\[2pt]
\small Department of Physics, Shahid Beheshti University, Tehran, Iran\\
\small School of Physics, Institute for Research in Fundamental Sciences (IPM), Tehran, Iran}

\begin{document}
\maketitle
\begin{abstract}
When proton and neutron scattering amplitudes nearly cancel, the
predicted dark matter recoil yield in tungsten can be sensitive to
the assumed nuclear response. Tungsten is a constituent of the
calcium tungstate targets used by CRESST. Motivated by a high-energy
recoil candidate reported by LUX-ZEPLIN (LZ), we study a benchmark
for endothermic scattering, in which a \(1\,\mathrm{TeV}\) dark
matter particle uses part of its initial kinetic energy to
transition to a state \(300\,\mathrm{keV}\) heavier.
For the spin-independent one-body interaction \(\mathcal{O}_1\),
we compare a Helm prescription that assigns protons and neutrons
the same form factor within each tungsten isotope with monopole
form factors derived from separate HFB14 proton and neutron
densities. We minimize the ratio of the predicted tungsten yield
to the modeled xenon signal yield in the LZ candidate window.
When the proton and neutron couplings are optimized separately
for each tungsten model, the HFB14 minimum is about \(166\) times
the Helm minimum with a shell-model xenon response and about
\(6.2\) times the Helm minimum with a Helm xenon response. With
shell-model xenon, however, HFB14 gives a lower yield ratio when
both tungsten models are evaluated at the couplings that minimize
the HFB14 ratio.
Giving the HFB14 proton and neutron form factors a common shape
while preserving their combined scattering amplitude for equal
couplings brings the minimum close to the Helm result. This
control shows that the difference between the proton and neutron
form-factor shapes can matter near cancellation. The comparison
does not determine how much cancellation occurs in physical
tungsten, fit the LZ event, or set a CRESST exclusion limit.
\end{abstract}

\section{Introduction}\label{sec:introduction}

Extending direct-detection searches to higher nuclear recoil energies
opens a window onto dark-matter interactions that can produce little
signal at low recoil energies. In a xenon analysis extending to
approximately \(270\,\mathrm{keV}\), the LUX-ZEPLIN (LZ) Collaboration
reported a candidate nuclear recoil with a reconstructed energy of
approximately \(248\,\mathrm{keV}\)~\cite{LZ2026}. The event does not
establish a dark-matter origin, but it motivates a comparison between
targets: if an endothermic dark-matter signal is normalized in a
xenon recoil window around the candidate, how sensitive is the predicted tungsten
yield, relative to the predicted xenon yield in a recoil window around
the candidate, to the nuclear responses and the neutron-to-proton
coupling ratio \(c_n/c_p\)?

In endothermic inelastic dark matter (iDM), the incident particle
scatters into a heavier state with mass splitting
\(\delta>0\)~\cite{TuckerSmithWeiner2001}. For a recoil energy \(E_R\)
on a nucleus of mass \(m_A\), the minimum incident speed in the
detector frame is
\begin{equation}
 v_{\min}(E_R)
 = \frac{m_A E_R/\mu_{\chi A}+\delta}{\sqrt{2m_A E_R}},
 \qquad
 \min_{E_R>0}v_{\min}(E_R)
 = \sqrt{\frac{2\delta}{\mu_{\chi A}}},
 \label{eq:inelastic-vmin}
\end{equation}
where \(\mu_{\chi A}\) is the dark-matter--nucleus reduced mass and
natural units are used. The minimum occurs at
\(E_R=\delta\mu_{\chi A}/m_A\). At fixed dark-matter mass and splitting,
scattering on tungsten can therefore occur at incident speeds below
the kinematic threshold for xenon. Whether that advantage produces
a larger yield in a finite recoil window also depends on the
nuclear response and the part of the halo speed distribution sampled
by each target.

Bramante et al.\ identified tungsten as a complementary target for
large endothermic splittings~\cite{Bramante2016}. Its experimental
relevance comes from the scintillating \(\mathrm{CaWO_4}\) crystals
used by CRESST, whose detector modules record both phonon and
scintillation signals~\cite{Abdelhameed2019CRESSTIII}. Song et al.\
used crystal-characterization data from the CRESST setup to
constrain inelastic scattering at high recoil
energies~\cite{Song2021}, and Olmi performed a dedicated analysis
combining multiple modules from CRESST-II Phase 2~\cite{Olmi2020}.
In connection with the LZ candidate, Su et al.\ examined whether a
future CRESST exposure could test a representative endothermic
interpretation~\cite{Su2026}, while Graham et al.\ investigated the
role of the high-speed halo tail and other ways to test such an
interpretation with heavy elements~\cite{Graham2026}. We ask a
different question: for fixed benchmark kinematics and recoil
windows, how much of the predicted Xe--W contrast depends on the
assumed nuclear responses?

For the leading spin-independent one-body operator
\(\mathcal{O}_1\), assigning protons and neutrons the same form
factor within an isotope gives an amplitude proportional to
\([Zc_p+(A-Z)c_n]F_A(q)\), where \(Z\) and \(A\) are the atomic and
mass numbers and \(q\) is the momentum transfer. In this
approximation, the proton and neutron contributions to a single
isotope cancel at \(c_n/c_p=-Z/(A-Z)\) for all \(q\), but the same
coupling ratio cannot cancel every isotope in a natural
mixture~\cite{Feng2011,Yaguna2017}. If the proton and neutron form
factors have different momentum dependences, the coupling ratio
required for cancellation can also vary with \(q\). The importance
of finite-momentum nuclear responses has been studied for
xenon--argon complementarity~\cite{Cheek2023}. In the present Xe--W
comparison, changing the coupling ratio affects both the tungsten
yield and the xenon yield used to normalize it. The coupling ratio
that most strongly suppresses tungsten therefore need not minimize
the xenon-normalized yield.

We examine this distinction at
\((m_\chi,\delta)=(1\,\mathrm{TeV},300\,\mathrm{keV})\). We compare
a common Helm prescription for tungsten with separate proton and
neutron monopole form factors derived from HFB14 densities,
considering both common-Helm and shell-model-based xenon responses.
We distinguish changes at a fixed coupling ratio from changes in
the minimum obtained by optimizing the couplings separately for
each response prescription. To isolate the role of the relative
proton and neutron form-factor shapes within the HFB14 model, we
also impose a common shape while preserving its isoscalar
amplitude. The numerator in this comparison is the predicted yield
of an idealized elemental-tungsten exposure, not a detector-level
prediction for CRESST.

As a secondary check, we apply two screening prescriptions
motivated by the absence of events in the reported high-energy LZ
sideband and examine their sensitivity to the high-speed halo
tail~\cite{LZ2026,Rodd2026,DelepineKhalil2026,Das2026}. The zero
count was reported in the detector-signal plane; our recoil-energy
sideband is a proxy, not an experimental counting bin. Neither
screen changes the central comparison. The analysis does not fit
the LZ event or set a CRESST exclusion limit.

Section~\ref{sec:methods} defines the rate ratios, nuclear
responses, and recoil-window proxies. Section~\ref{sec:results}
presents the Xe--W response comparison and separates changes in
the tungsten yield from changes in the xenon normalization.
Section~\ref{sec:discussion} discusses the limitations of the
nuclear and detector modeling, and Section~\ref{sec:conclusion}
summarizes the conclusions. Appendices~\ref{app:central-details}
and~\ref{app:extended-proxies} provide the detailed benchmark
comparisons and the recoil-window, sideband, and halo checks.

\section{Methods}\label{sec:methods}

We model spin-independent inelastic scattering with the operator \(\mathcal O_1\) in the nonrelativistic effective theory~\cite{Barello2014}, use a common Helm form factor for the proton and neutron contributions within each isotope~\cite{Helm1956}, and vary their coupling ratio as in isospin-dependent rate comparisons~\cite{Feng2011}. In this coherent response, the proton and neutron amplitudes have opposite signs for \(c_n/c_p<0\), allowing destructive interference (for example, at $q=0$). For fixed particle and halo parameters, let \(r=c_n/c_p\) and define \(R(r)=N_{\mathrm W}(r)/N_{\rm cand}(r)\) and \(T(r)=N_{\rm SB}(r)/N_{\rm cand}(r)\). Here \(N_{\mathrm W}\), \(N_{\rm cand}\), and \(N_{\rm SB}\) are expected signal counts for the idealized tungsten exposure, the LZ candidate-window proxy, and the high-energy LZ sideband proxy, respectively. The xenon windows are motivated by the LZ analysis and the sideband discussion of Rodd et al.~\cite{LZ2026,Rodd2026}; the ratios and screening prescriptions below are defined for this study, not taken from an experimental likelihood. For each halo separately, we report \(R_{\rm iso}=R(1)\), and the minimum $R_{\min}$ over the directions that satisfy $T\le T_{\rm cut}$ when a screen is specified (over all directions otherwise). We report $f_{\rm surv}=R_{\min}/R_{\rm iso}$ when the screened minimum exists and the positive isoscalar reference itself passes. A failed isoscalar value is shown only as an unscreened reference, not as an allowed rate. The minimization includes the pure-neutron direction; the plotted range is only a zoom. These quantities are defined for the $\mathcal O_1$ rate comparison, with common Helm as the baseline and the response variations specified below; they do not come from a detector likelihood. The goal is not to test whether inelastic dark matter can fit the LZ candidate event, but to quantify how relaxing the isoscalar assumption changes the predicted tungsten rate after normalization to the LZ candidate window and application of the sideband screen.

\paragraph{Scope of the response calculation.} We retain only the leading one-body coherent response to $\mathcal O_1$, with endothermic kinematics entering through $v_{\min}$, and use the same coupling vector in both targets and both Xe windows. The W nucleus remains in its ground state: the scalar-density multipole $M_L$ has parity $(-1)^L$, and elastic diagonal matrix elements require even $L$ and $L\le 2J$. NUBASE2020 assigns $J^\pi=0^+$ to $^{180,182,184,186}$W and $J^\pi=1/2^-$ to $^{183}$W~\cite{NUBASE2020}, so only the elastic monopole contributes for these isotopes. Deformation can change that monopole without supplying a separate elastic quadrupole. Isotope rates, not isotope amplitudes, are added. Common Helm assumes identical proton and neutron shapes within each isotope; shell-model Xe relaxes this approximation. The W radius tests vary only the Helm diffraction radius, with no calibrated distribution for that radius. This calculation does not quantify higher-order or two-body nuclear corrections; even terms that are small at the isoscalar direction need not be small relative to a cancellation-suppressed rate.

\subsection{Rate matrices and Helm prescription}\label{sec:matrices}

Let $c=(c_p,c_n)^{\mathsf T}$. Up to an overall particle-physics and local-density factor common to all three windows, the counts are $N_j\propto c^{\mathsf T}M_jc$, where
\begin{equation}
 M_j=\mathcal E_j\sum_{A\in j} f_A \int dE_R\, A_j(E_R)\,
 \eta(v_{\min,A}(E_R))\sum_{L} g_{AL}(q)g_{AL}(q)^{\mathsf T}.
 \label{eq:rate-matrix}
\end{equation}
Here $\mathcal E_j$ is the exposure, $A_j$ the window acceptance including migration where applicable, and $f_A=A x_A/\sum_B B x_B$ for isotope number fractions $x_A$ within the element. We take $m_A=A\,m_u$ and $q=\sqrt{2m_A E_R}/(\hbar c)$ in inverse-length units, with $m_u$ expressed in energy units. The lab-frame mean inverse speed is $\eta(v)=\int_v^\infty f_{\rm lab}(u)\,du/u$ for a normalized speed density $f_{\rm lab}$. The real proton and neutron amplitude components are in $g_{AL}$; the HFB14 monopole is specified below, and the shell-model Xe components and Helm fallbacks are specified in Appendix~\ref{app:xe-response}. The sum over multipoles is incoherent, but the two components of each $g_{AL}$ interfere.

In common Helm, $g_{A0}=(Z,A-Z)^{\mathsf T}F_A$ and higher multipoles are omitted. The signed form factor is
\begin{equation}
 F_A(q)=\frac{3j_1(qR_A)}{qR_A}\,e^{-(qs)^2/2},\qquad
 R_A^2=d_A^2+\frac{7\pi^2a^2}{3}-5s^2,
\end{equation}
with $d_A=(1.23 A^{1/3}-0.60)\,\mathrm{fm}$, $a=0.52\,\mathrm{fm}$, $s=0.90\,\mathrm{fm}$ and $F_A(0)=1$~\cite{LewinSmith1996}. The W radius variations multiply $R_A$ for the indicated species only, not $s$.

With $M_{\rm cand}$ positive definite, the denominator is strictly positive for every nonzero coupling vector. Since rescaling $c$ leaves the ratio unchanged, the unscreened extrema over directions are the generalized eigenvalues of the tungsten and candidate matrices. Finite $r$ is supplemented by $c_p=0$; plotting limits do not restrict this space. We omit rank-deficient candidate matrices from this full-direction optimization. The screened minimum compares allowed stationary directions with the boundary
\begin{equation}
 c^{\mathsf T}(M_{\rm SB}-T_{\rm cut}M_{\rm cand})c=0.
\end{equation}
We define $V(c)=R(c)/R_{\rm iso}$, using the model-specific positive isoscalar reference whether or not it passes the screen. The symbol $V_{\min}$ denotes the unscreened minimum. In contrast, $f_{\rm surv}$ uses the screened minimum and is undefined if the isoscalar direction fails the screen.

\subsection{Reproducibility and inputs}\label{sec:inputs}

The LZ template and acceptance CSVs were digitized from vector paths in Fig.~1 (the isoscalar 1 TeV, 300 keV template) and Fig.~S2 (final nuclear-recoil acceptance) of the pinned arXiv version in Ref.~\cite{LZ2026}; they are not official numerical releases. The template is used only for the shape cross-check. The ROI proxy is 5.4--270 keV in reconstructed energy. We choose 225--270 and 350--590 keV as the candidate and sideband proxies, respectively, motivated by the LZ candidate and the sideband discussion in Refs.~\cite{LZ2026,Rodd2026}. These energy intervals are analysis choices, not detector-level bin definitions. Writing \(P_j(E_R)\) for the Gaussian migration probability into window \(j\), we use \(A_{\rm cand}=A_{\rm ROI}P_{\rm cand}/P_{\rm ROI}\), with the digitized \(A_{\rm ROI}\) set to zero above 300 keV, the end of the digitized true-recoil input (no extrapolation or detector-threshold claim), and \(A_{\rm SB}=P_{\rm SB}\) (unit sideband efficiency apart from migration). The Gaussian width is \(\sigma(E_R)=[(23\,\mathrm{keV})^2(E_R/248\,\mathrm{keV})+(0.093E_R)^2]^{1/2}\). LZ quotes separate statistical and systematic errors on the candidate energy~\cite{LZ2026}; adding them in quadrature here is a migration-proxy choice, not a calibrated event-by-event resolution. Appendix~\ref{app:side-migration} instead tests a statistical-only width and coherent shifts of the migration mean. These are energy proxies, not an S1c--S2c response. Exposures are 2.84 tonne-years of Xe and one tonne-year of elemental W, with unit W acceptance over 30--600 keV in true recoil energy. The window integrals use trapezoidal quadrature with 12,001 points per target (Xe: 0.001--2000 keV).

The Standard Halo Model (SHM) uses $(v_0,v_{\rm esc},v_{\rm lab})=(238,544,250)\,\mathrm{km/s}$. The secondary Gaia-informed proxy and its tail extrapolation are described in Appendix~\ref{app:proxy-methods}.

\subsection{Isotope-resolved W density monopoles}\label{sec:w-densities}
We use proton and neutron radial densities from the IAEA RIPL-3 retrieval labeled HFB14~\cite{Capote2009,IAEAHFB}. The five isotope number abundances used in the code agree with the CIAAW tungsten tabulation~\cite{CIAAWW}. For $A=180,182,183,184,186$ each saved HTML result provides 150 rows on $0$--$14.9\,\mathrm{fm}$ in steps of $0.1\,\mathrm{fm}$, despite the header field \texttt{nrho=200}. We integrate only the supplied interval, without adding an extrapolated tail. The raw integrals $4\pi\int r^2\rho_s\,dr$ differ by less than 0.082\% from their respective particle counts. In units with $q$ in inverse length, the signed point-nucleon monopoles are
\begin{equation}
F_s^{(A)}(q)=\frac{\int_0^{14.9\,\mathrm{fm}}r^2\rho_s^{(A)}(r)j_0(qr)\,dr}{\int_0^{14.9\,\mathrm{fm}}r^2\rho_s^{(A)}(r)\,dr},\qquad s=p,n.
\label{eq:ff}
\end{equation}
Here $j_0$ is the spherical Bessel function of order zero; the numerator is the radial part of the three-dimensional Fourier transform of a spherical density (see Ref.~\cite{LewinSmith1996} for the standard density-to-form-factor relation).
We use Simpson quadrature for these transforms and the amplitude vector $(ZF_p,(A-Z)F_n)^{\mathsf T}$ for the leading one-body coherent response~\cite{Hoferichter2016}. We integrate its outer product with the recoil and halo weights and sum isotope matrices with mass weights proportional to $A$ times the isotope number abundance. The proton and neutron signs are retained before squaring; amplitudes of different isotopes are not added coherently. This construction uses the supplied radial profiles as effective spherical point-nucleon densities. Normalizing them enforces the particle counts at $q=0$ but does not test their shapes or the relative proton--neutron phase at finite $q$. The elastic selection rule fixes the allowed multipole rank, not its radial matrix element. We do not restore good angular momentum or compute laboratory ground-state matrix elements from the deformed many-body states (including the odd-$A$ state); deformation can contribute to the monopole itself. We have no independent validation of these W amplitudes in the recoil range considered. HFB14 identifies the provenance of the retrieved tables, not an interaction inferred from their radial profiles. The core W comparison uses Helm and HFB14; no verified Gogny D1S
density input is used. We exclude the RIPL-4 BSkG3 densities from
the benchmark comparisons because the proton and neutron column
assignments inferred from the density integrals conflict with those
in the accompanying documentation~\cite{RIPL4BSkG3}.
Appendix~\ref{app:w-shape-tests} separately gives two
phenomenological monopole tests.

\paragraph{HFB14 shared-shape control.} For each W isotope we construct $F_*^{(A)}=[ZF_p^{(A)}+(A-Z)F_n^{(A)}]/A$ and use the amplitude vector $(Z,A-Z)^{\mathsf T}F_*^{(A)}$. This keeps the HFB14 isoscalar amplitude unchanged at every momentum, while imposing a common shape on the two species within each isotope. Isotope weights, halo, recoil window, and Xe responses are unchanged. The control is a mathematical restriction of HFB14, not a new microscopic density prediction.

\paragraph{Secondary sideband checks.} We compare fixed-normalization and count-only screens, with proxy cuts $T\le2.3273$ and $T\le9$, respectively. These correspond to different normalization assumptions, not confidence levels for a common test. Throughout this paper, ``allowed,'' ``passes,'' and ``survives'' in connection with a screen refer only to the stated energy-window proxy and cut; they never imply experimental acceptance or exclusion. Neither screen changes the central comparison. Appendix~\ref{app:proxy-methods} gives the assumptions and derivations.

\paragraph{Numerical precision.} Rounded values in the main comparison summarize the model calculations. Extra digits in diagnostic tables and machine-readable files are for numerical cross-checks only. Grid convergence neither validates the nuclear or detector response nor supplies a physical error bar.

\section{Results}\label{sec:results}
\subsection{Crossed W--Xe response comparison}\label{sec:crossed-responses}
Table~\ref{tab:core-cross} holds Xe fixed along each row and W fixed down each column. Each cell is separately minimized; fixed-direction comparisons are reported separately in Table~\ref{tab:w-fixed-swap}. The bold entry uses the same nominal prescription in both elements.

\begin{table}[!htbp]
\centering\small
\caption{Independently optimized $R_{\min}$ at the central SHM benchmark. All coupling directions pass both proxy screens for each listed Xe prescription. ``Shared'' denotes the HFB14 shared-shape control.}
\label{tab:core-cross}
\begin{tabular}{@{}lrrr@{}}
\toprule
Xe prescription & Helm W & HFB14 W & Shared W \\
\midrule
Shell model with Helm fallbacks & 0.0103 & 1.70 & 0.0106 \\
Common Helm & \textbf{1.86} & 11.6 & 1.92 \\
\bottomrule
\end{tabular}

\vspace{1em}
\begingroup
\makeatletter
\def\@captype{figure}
\makeatother
\includegraphics[width=.90\linewidth]{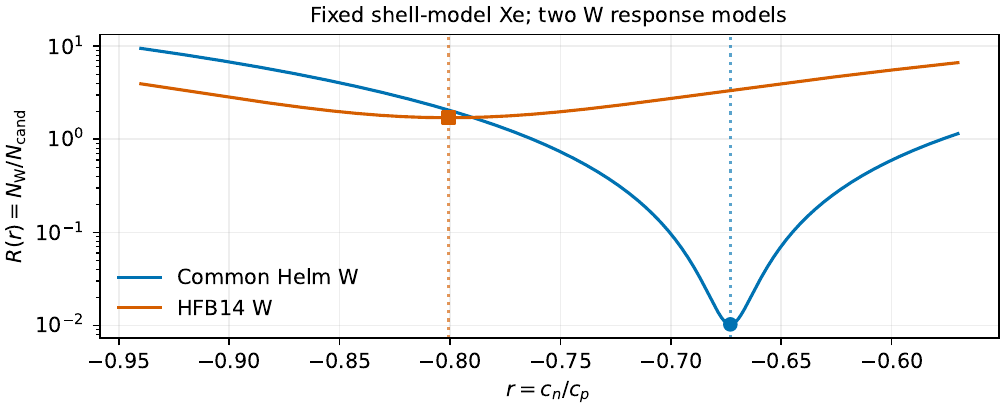}
\caption{Direct $R(r)=N_{\rm W}/N_{\rm cand}$ comparison for the first two cells of the shell-model Xe row of Table~\ref{tab:core-cross}. Only the W prescription changes: these are common-Helm and HFB14 density-monopole model curves, not a determination of the physical W response. The circle and square mark the two independent global minima, at $r\simeq-0.6730$ (Helm) and $r\simeq-0.8006$ (HFB14). The vertical guides show where to read the value of the other curve at that same coupling. The displayed $r$ interval is restricted; the optimization also includes the pure-neutron direction. The ordinate is logarithmic.}
\label{fig:table1-R}
\endgroup
\end{table}
\FloatBarrier

At fixed shell-model Xe, the HFB14 shared-shape control returns a near-Helm minimum ($0.01059$ rather than $0.01028$), while the unconstrained HFB14 shapes give $1.70433$. The control and full HFB14 have the same isoscalar $R=68.7646$; their minimizing $c_n/c_p$ are $-0.673079$ and $-0.800584$, respectively. The result identifies relative proton--neutron shape dependence within this HFB14 construction as important for the optimized minimum. It is not a physical-W prediction or a universal decomposition of the Helm--HFB14 contrast.

Doubling the number of recoil intervals changes all minima in Table~\ref{tab:core-cross} by less than $3\times10^{-7}$ relative for the stated inputs. This numerical check does not address the accuracy of the response models or the missing HFB14 radial rows.

\FloatBarrier
\subsection{Separating tungsten suppression from xenon normalization}\label{sec:central}
At the SHM benchmark $(m_\chi,\delta)=(1\,\mathrm{TeV},300\,\mathrm{keV})$, Table~\ref{tab:w-fixed-swap} illustrates why an independently optimized minimum must not be read as a change at fixed coupling. To separate the source of this difference, define at fixed nonzero $c_p$ and finite $r=c_n/c_p$
\begin{equation}
U(r)=\frac{N_{\rm W}(r)}{N_{\rm W}(1)},\qquad
D_X(r)=\frac{N_{{\rm cand},X}(r)}{N_{{\rm cand},X}(1)},\qquad
V_X(r)=\frac{R_X(r)}{R_X(1)}=\frac{U(r)}{D_X(r)} .
\end{equation}
Here $X$ denotes the Xe prescription and each isoscalar count uses its own model. The intrinsic W optimum minimizes $U$ at fixed $c_p$; it need not minimize $V_X$. The count ratio is homogeneous in $c$, so its optimization also includes the pure-neutron direction. The baseline maximum sideband ratio $T$ lies below both cuts for each Xe prescription; here $V_{\min}=f_{\rm surv}$.

\begin{figure}[!htbp]
\centering
\includegraphics[width=0.87\linewidth]{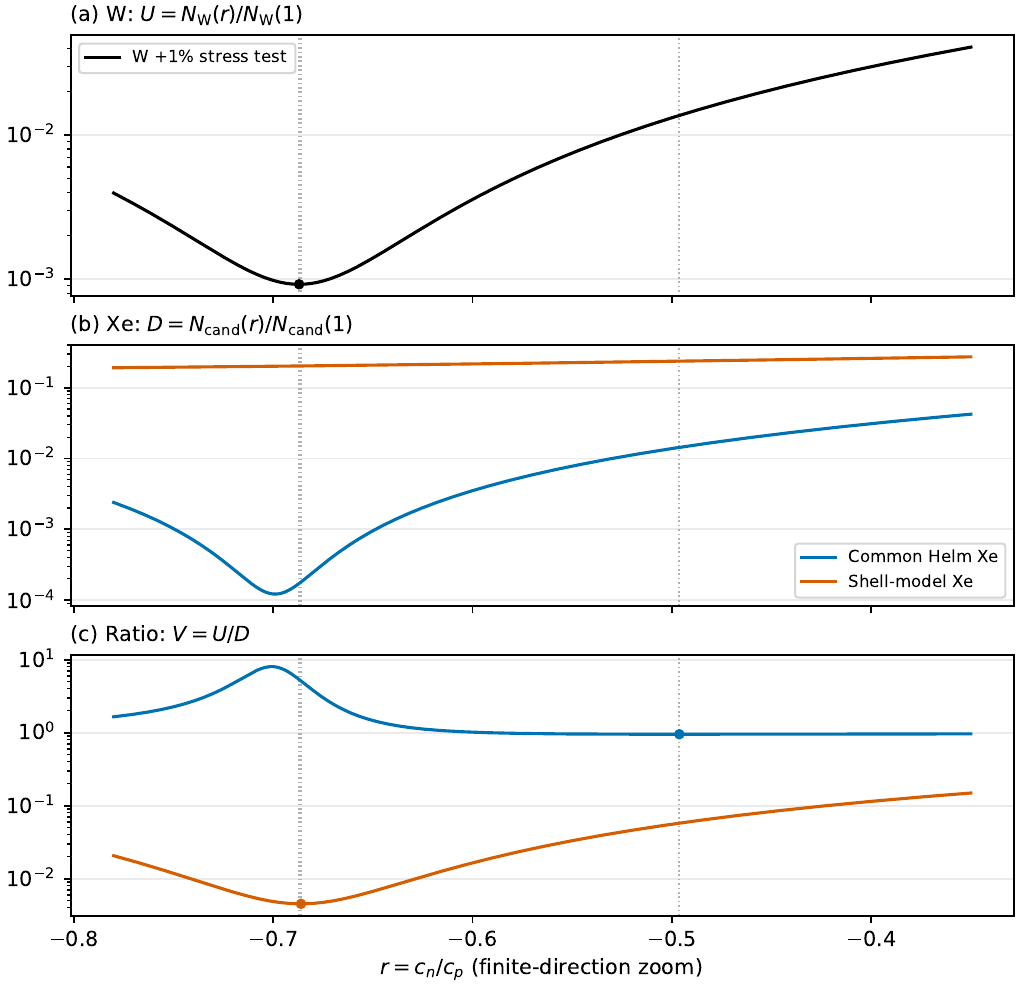}
\caption{Central SHM benchmark with the same illustrative $+1\%$ W shift in all panels: (a) the W fraction at fixed $c_p$; (b) the Xe candidate acceptance integral relative to its isoscalar value in each Xe model; (c) their quotient. Dots mark the minima of $U$ and $V_X$; vertical guides show these same directions across panels. The minimization of $V_X$ includes the pure-neutron direction outside the plotted range.}
\label{fig:central-decomposition}
\end{figure}

The decomposition is useful even before optimization. In the illustrative $+1\%$ W neutron-diffraction-radius test, hold W fixed and start at the common-Helm Xe optimum. Changing Xe alone at that direction leaves $U=1.369\%$ but lowers $V_X$ from $95.34\%$ to $5.78\%$; reoptimizing with shell-model Xe lowers it further to $0.454\%$ (Fig.~\ref{fig:central-decomposition}; Appendix~\ref{app:central-details}, Table~\ref{tab:fixed-directions}). Near the intrinsic W dip the Helm Xe candidate integral also nearly cancels, so the small denominator offsets the small $U$. The shell-model Xe integral stays larger relative to its own isoscalar value there. A purely multiplicative change of the candidate integral cancels in $D_X$, so the difference is not explained by isoscalar normalization alone.

\FloatBarrier
\subsection{Sensitivity of the Helm minimum to the tested W responses}\label{sec:hfb-central}
Common Helm imposes the same momentum dependence on proton and neutron amplitudes in each W isotope. In that limit a single isotope cancels at $r=-Z/(A-Z)$ at every momentum; the natural isotope mixture limits the cancellation. A relative change of proton and neutron shapes can instead make the cancellation direction momentum dependent. At fixed shell-model Xe, shifting only the W neutron Helm diffraction radius by $\pm1\%$ changes the normalized minimum from $0.01540\%$ to $0.416$--$0.454\%$. With common-Helm Xe, the same test shifts it from $8.41\%$ to $56.85$--$95.34\%$ (Appendix~\ref{app:central-details}, Table~\ref{tab:w-minima}). The numerical ranges therefore refer to different Xe normalizations and must not be combined into one transition or interpreted as uncertainty bounds.

For the W models tested, Table~\ref{tab:w-fixed-swap} gives independently optimized minima of $0.0103$ (common Helm) and $1.70$ (HFB14 density monopoles) at fixed shell-model Xe, a model-to-model ratio of about 166. But at the HFB14-W optimum, the same W swap lowers $R$ from $2.06$ to $1.70$; at the isoscalar direction it increases $R$ by about 3\%. At a shared direction the Xe denominator cancels in the ratio between the two W prescriptions. It does not cancel between independently chosen directions. With common-Helm Xe, the two independently optimized minima instead differ by a factor of about 6.2 (Appendix~\ref{app:extended-proxies}, Table~\ref{tab:w-window}, baseline W window). The comparison thus depends on the coupling dependence of the Xe normalization, not merely on an overall normalization factor. For context, the coherent isotope limit of Feng et al.~\cite[Eqs.~(6)--(7)]{Feng2011} gives $V_{q=0}=F_{\rm Xe}/F_{\rm W}$, where $1/F_Z$ is the reduced-mass-weighted suppression for element $Z$. With our isotope abundances at $m_\chi=10$ GeV, the separate maxima of $1/V_{q=0}$ and $V_{q=0}$ are 11.06 and 2.76, compared with their Xe--W and W--Xe entries of 10.91 and 2.98. Their 166.15 is a W--Ca entry. Our factor of about 166 instead compares two independently optimized finite-recoil $R_{\min}$ values with shell-model Xe fixed; it is neither a Feng conversion factor nor a W-response change at fixed coupling.

\begin{table}[!htbp]
\centering\small
\caption{Swap of W response at shared coupling directions, with fixed shell-model Xe at the central SHM benchmark. Bold entries are the independent minima; the corresponding $f_{\rm surv}$ are $0.01540\%$ (Helm) and $2.4785\%$ (HFB14). All three directions pass both screens. The last column compares models at a shared direction, not at independent optima.}
\label{tab:w-fixed-swap}
\begin{tabular}{@{}lrrrr@{}}
\toprule
Shared direction & $r$ & $R$ (Helm W) & $R$ (HFB14 W) & HFB14/Helm \\
\midrule
Helm-W optimum & $-0.6730$ & \textbf{0.0103} & 3.35 & $\simeq326$ \\
HFB14-W optimum & $-0.8006$ & 2.06 & \textbf{1.70} & 0.828 \\
Isoscalar & 1 & 66.7 & 68.8 & 1.03 \\
\bottomrule
\end{tabular}
\end{table}

With HFB14 W held fixed, switching between the two tested Xe responses changes the optimum; Appendix~\ref{app:central-details}, Table~\ref{tab:hfb-shared}, gives the comparison at shared coupling directions. The shared-shape control isolates a change within the HFB14 prescription at fixed isoscalar amplitude. Neither this control nor the Helm--HFB14 contrast measures departures from physical W.

\subsection{Signed isotope spectra at the two optima}\label{sec:signed-isotopes}
With shell-model Xe fixed, we define the signed difference for W isotope $A$ at a \emph{shared} direction $r$ as
\begin{equation}
\Delta_A(E_R;r)=
\frac{dN_{{\rm W},A}^{\rm HFB14}/dE_R-dN_{{\rm W},A}^{\rm Helm}/dE_R}
     {N_{\rm cand}^{\rm shell}(r)} .
\end{equation}
We use the W exposure, isotope mass weights, and true-recoil window of Table~\ref{tab:core-cross}. Both spectra use the same $c=(1,r)$ and the same Xe denominator within each panel, including the sign of proton--neutron interference before squaring each W amplitude. The denominator is recomputed for the other direction. We sum rates, not amplitudes, across isotopes. No smoothing, absolute values, or separate isoscalar normalizations enter the difference.

\begin{figure}[!htbp]
\centering
\includegraphics[width=\linewidth]{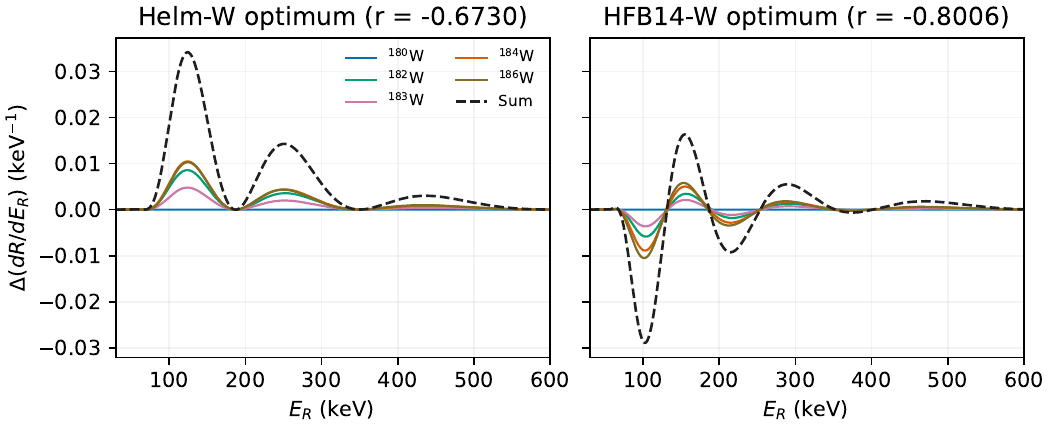}
\caption{Signed difference between the HFB14 density-monopole and common-Helm W models, with shell-model Xe fixed. Both W models are evaluated at the Helm-W optimum ($r=-0.6730$, left) and at the HFB14-W optimum ($r=-0.8006$, right). The dashed curve is the isotope sum. Negative values indicate a smaller HFB14 rate at that recoil and shared direction, not a negative count rate. Both panels have the same vertical scale.}
\label{fig:signed-isotopes}
\end{figure}

Integrating the signed curves over 30--600 keV and summing the isotopes yields $+3.33657$ at the Helm optimum and $-0.35509$ at the HFB14 optimum, reproducing the fixed-direction differences of Table~\ref{tab:w-fixed-swap}. At the Helm optimum the largest integrated contributions are from $^{184}$W ($+1.02481$), $^{186}$W ($+1.00017$), and $^{182}$W ($+0.84077$). At the HFB14 optimum $^{186}$W ($-0.16397$) and $^{184}$W ($-0.11039$) give the largest negative contributions. This sign reversal is a comparison between model responses at different shared directions; it is not a physical-W spectral determination.

\subsection{Crossed check of SHM speeds}\label{sec:crossed-halo}
At $m_\chi=1$ TeV and $\delta=300$ keV we hold both windows and the shell-model Xe prescription fixed, recompute both target integrals at each SHM point, and minimize $R$ separately for each W prescription. We vary each speed about baseline in turn and add the two corners with all speeds shifted down or up together. Table~\ref{tab:crossed-halo} reports all nine points.

\begin{table}[!htbp]
\centering\small
\caption{Nine sampled SHM speed triplets in km/s. At fixed shell-model Xe the last column compares independent minima of the two W models, not a swap at one coupling or an estimate for physical W.}
\label{tab:crossed-halo}
\begin{tabular}{@{}rrrrrr@{}}
\toprule
$v_0$ & $v_{\rm esc}$ & $v_{\rm lab}$ & $R_{\min}$ (Helm W) & $R_{\min}$ (HFB14 W) & HFB14/Helm \\
\midrule
238 & 544 & 250 & 0.01028 & 1.70433 & 165.82 \\
218 & 544 & 250 & 0.01134 & 1.95304 & 172.29 \\
258 & 544 & 250 & 0.00960 & 1.54661 & 161.07 \\
238 & 524 & 250 & 0.01197 & 2.06452 & 172.46 \\
238 & 564 & 250 & 0.00935 & 1.50805 & 161.28 \\
238 & 544 & 235 & 0.01164 & 1.99765 & 171.69 \\
238 & 544 & 265 & 0.00937 & 1.50917 & 160.99 \\
218 & 524 & 235 & 0.01613 & 2.99226 & 185.55 \\
258 & 564 & 265 & 0.00818 & 1.24587 & 152.40 \\
\bottomrule
\end{tabular}
\end{table}

HFB14 gives the higher optimized minimum at every sampled point. At each point's Helm optimum, changing W to HFB14 increases $R$; at that point's HFB14 optimum it decreases $R$. The global maximum of the Xe sideband ratio is at most $2.051$ across these points, so both proxy screens retain every direction. The largest relative change in these independently optimized minima on doubling the recoil intervals is $2.33\times 10^{-7}$ or less. These finite stress tests are not a halo fit, uncertainty interval, or proof of stability throughout a continuous halo-parameter domain.
\FloatBarrier

\subsection{What survives the proxy tests}\label{sec:stress-summary}
At the central benchmark, the ordering of the independently optimized Helm and HFB14 W minima persists under the separate W-window and Xe candidate-proxy variations tested for both Xe prescriptions. Across the 36 Xe settings at fixed W window, the paired HFB14/common-Helm ratio spans 156--176 with shell-model Xe and 5.93--6.63 with common-Helm Xe. Neither screen changes the minima or their isoscalar references in these variations (Appendix~\ref{app:extended-proxies}). The same Helm--HFB14 ordering holds at the two additional SHM benchmarks and at the sampled points on the 1 TeV splitting slice with shell-model Xe (Appendix~\ref{app:hfb-extension}). The broad SHM halo-parameter and mass--splitting scans remain Helm-based; the nine crossed points of Sec.~\ref{sec:crossed-halo} do not establish this ordering across either broad grid.

Screening is secondary to the central Xe--W comparison. For the tested common-Helm responses with standard SHM at $(1100\,\mathrm{GeV},350\,\mathrm{keV})$, the maximum approaches but does not cross the plug-in cut ($T_{\max}=2.298<2.327$). The halo-tail, screen-status and matrix-rank checks are documented in Appendix~\ref{app:extended-proxies} and Appendix~\ref{app:gaia-cutoff}; they are not detector limits or halo uncertainty estimates.

\section{Discussion}\label{sec:discussion}
The deep common-Helm minimum is not robust to the W response changes tested here. Keeping the evaluation direction fixed distinguishes a change in the W integral from a change in the Xe normalization; testing that same direction against the Xe sideband is a third operation. Agreement with the isoscalar spectrum alone does not validate the proton--neutron interference near cancellation. The shell-model Xe shape comparison and accepted composition are documented in Appendix~\ref{app:extended-proxies}; neither validates the near-cancellation amplitudes.

HFB14 supplies the baseline microscopic W densities. The two-parameter Fermi and deformation variants are phenomenological checks, not additional microscopic inputs. The Xe shell-model and W density-monopole calculations are not matched. The elastic scalar selection rules restrict the W response considered here to a monopole even for $^{183}$W; deformation can affect that monopole. The restriction does not bound omitted higher-order or two-body amplitudes near destructive interference~\cite{Hoferichter2019}. Recoil-grid and finite radial-grid checks test numerical stability with the supplied input, not the size of an unknown continuation or the accuracy of the nuclear model (Appendix~\ref{app:central-details}).

At the central benchmark, with the coupling direction held fixed, the shell-model Xe candidate integral is $0.332$ times the Helm result at $r=1$, but $191.5$ and $17.0$ times that result at the Helm-W and HFB14-W optima obtained with shell-model Xe, respectively (Table~\ref{tab:w-fixed-swap}). Thus the shell model gives a smaller isoscalar count but less suppression at these cancellation directions; this does not identify the sign of the bias relative to the physical response. The $^{131}$Xe $L=2$ contribution is below $0.09\%$ of the candidate integral and below $0.56\%$ of the sideband integral at both optima. Removing it and reoptimizing raises each $R_{\min}$ by about $0.08\%$ without activating either screen. The contrast is already present in the monopoles. For elastic scattering through this parity-even scalar density, $L$ is even and $L\leq 2J$; $^{131}$Xe permits $L=0,2$, whereas spin-$1/2$ $^{129}$Xe and the even-even Xe isotopes permit only $L=0$. This does not constrain other operators or many-body corrections.

In one accepted candidate-window example near the W cancellation, the $250$--$275$ MeV bin contributes about 27\% of the shell-model Xe integral (Appendix~\ref{app:extended-proxies}, Table~\ref{tab:xe-shares}). This high-$q$ weight is not itself evidence that the fitted amplitudes are reliable there. The sideband can reach still higher momenta (Appendix~\ref{app:xe-response}); its classifications away from the central point are particularly conditional on the response and migration proxies.

A physical estimate requires independently validated proton and neutron responses for the contributing W isotopes in the relevant momentum range, about 194--341 MeV in the benchmark momentum diagnostic (Appendix~\ref{app:w-diagnostic}). A detector-level interpretation would additionally require the signal response and an event or binned likelihood with backgrounds. Neither the digitized template nor the adopted count screens supply these ingredients.

\section{Conclusion}\label{sec:conclusion}
For the specific Helm and HFB14 density-monopole W models, the ratio of independent minima is about 166 with shell-model Xe but only 6.2 with common-Helm Xe at the central benchmark. The coupling-dependent Xe denominator changes the depth and location of the optimized dip; the ratio of minima is not a W-only observable. At a fixed coupling the Xe denominator cancels between the two W models, and the HFB14 model can give a smaller ratio than Helm. The shared-shape control explains sensitivity within that model, not proximity to the laboratory W response. The unmatched nuclear treatments, the unvalidated finite-$q$ proton--neutron cancellation in both targets, and the detector proxies preclude inferring a physical W cancellation depth, fitting the LZ event, or setting a CRESST exclusion. The secondary proxy screens change neither central minimum.

\paragraph{Data and code availability.} We have prepared a reproducibility package containing the integrated rate matrices, a standalone checker that needs no external inputs, and scripts to recompute the matrices and central diagnostics from source inputs. The core replay requires the exact digitized LZ Fig.~S2 acceptance, the Xe response coefficients, and the five RIPL-3 HFB14 W density files. The core integral replay was verified with local archived copies; the acceptance CSV was also regenerated from a fresh retrieval of the pinned public figure and matched byte for byte. The reproducibility materials have not been deposited. The exact input files are not bundled in the current reviewer-candidate package; authorized access to all exact files and an end-to-end replay starting from independently obtained inputs have not been established. The source identifiers, staging paths, and expected hashes accompany the scripts; Appendix~\ref{app:table1-replay} distinguishes the two procedures.

\FloatBarrier
\appendix
\section{Independent check of the tungsten radius perturbations}\label{app:nuclear-check}

For the three SHM benchmarks, we independently integrated the isotope rates using piecewise Gauss--Legendre quadrature, with breaks at the kinematic endpoints and the knots of the Xe acceptance interpolation. We integrated the boosted speed distribution numerically and evaluated the Helm amplitude with its trigonometric form. For each response, we minimized the rational quadratic \(R(r)=N_{\rm W}(r)/N_{\rm cand}(r)\) by checking the real roots of its derivative, the screen boundaries and the pure-neutron direction. This check uses the same physical inputs but not the production integrator or eigensolver. Across the nine cases and both screens, the maximum absolute differences between the two methods are \(1.41\times10^{-7}\) in \(f_{\rm surv}\) (expressed as a fraction) and \(6.43\times10^{-7}\) in the minimizing coupling ratio \(r_{\min}\). The global minima and the isoscalar references pass both screens for all nine cases shown; the loss of suppression is therefore not produced by the sideband cut.

\begin{figure}[!htbp]
\centering
\includegraphics[width=0.72\textwidth]{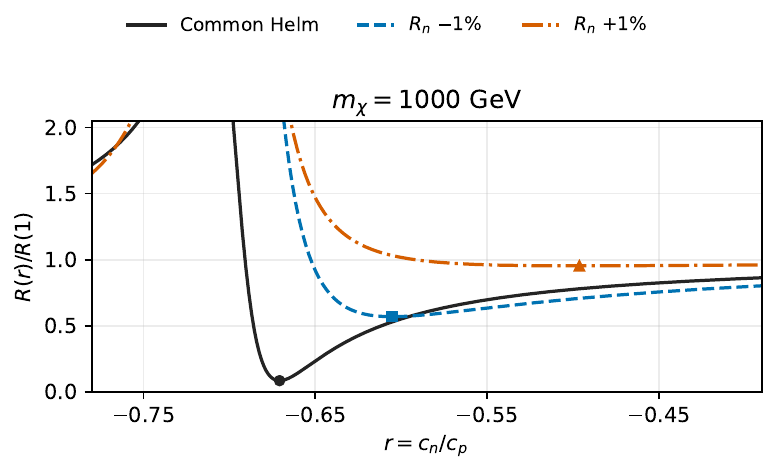}
\caption{At $(m_\chi,\delta)=(1000~\mathrm{GeV},300~\mathrm{keV})$, each curve is divided by its own isoscalar $R(1)$, so the heights do not compare absolute rates. The markers show the global minima in the displayed coupling interval. Neither screen changes them. Minimization includes the pure-neutron direction outside the display. Xe, the W proton radius, and the W surface thickness are held fixed. The independent integration check also covers the other two benchmarks.}
\label{fig:nuclear-check}
\end{figure}

For an individual W isotope with \(F_n(q)\neq 0\), the local cancellation direction is \(-ZF_p(q)/[(A-Z)F_n(q)]\). Shifting the neutron diffraction radius moves its Helm zeros relative to the proton zeros, so a constant coupling ratio no longer cancels the amplitude across the recoil window. In the tested models this changes both the depth and the position of the isotope-summed, Xe-normalized minimum. Figure~\ref{fig:nuclear-check} shows this effect using the corresponding isoscalar rate for each variant. This is an implementation check of the specified perturbations, not validation of a physical tungsten response.

\subsection{Central Helm parameter sensitivity}
We multiply the W proton and neutron diffraction radii by $(1+p)$ and $(1+p)(1+n)$, respectively, and vary their common Gaussian surface width $s$. At the central benchmark we sample $p,n\in\{-0.01,0,0.01\}$ and $s\in\{0.85,0.90,0.95\}$ fm. With shell-model Xe, the shared-shape subset ($n=0$) gives $R_{\min}=0.00869$--$0.01211$, whereas allowing the relative neutron shift gives $0.00869$--$0.34837$. With Helm Xe the full grid instead gives $1.575$--$24.133$. At the fixed HFB14 optimum with shell-model Xe, the same Helm grid gives $R=1.572$--$3.609$, bracketing the HFB14 value of $1.704$ at that direction. Neither screen removes a direction at this benchmark. Doubling the number of recoil intervals changes $R_{\min}$ across the sampled cases by at most $2.3\times10^{-7}$ relative. The grid is a sensitivity diagnostic: no W-data calibration or parameter covariance assigns statistical coverage to its spread.

\FloatBarrier
\section{Benchmark comparison with shell-model xenon responses}\label{app:xe-response}

We replace only the leading one-body \(\mathcal O_1\) Xe response in both window integrals. For Xe isotopes with mass numbers 128, 129, 130, 131, 132, 134, and 136, we use the fitted isoscalar and isovector \(M\) amplitudes of Ref.~\cite{Hoferichter2016}, Eq.~(52) and Tables IV and V, with \(u=(qb/\hbar c)^2/2\) for \(q\) in momentum-energy units. For each included multipole \(L\), the amplitude is \((c_p+c_n)\mathcal F^M_{+,L}/2+(c_p-c_n)\mathcal F^M_{-,L}/2\). We sum the squared multipole amplitudes, including \(L=2\) for \(^{131}\mathrm{Xe}\), without interference between multipoles. At zero momentum the monopole proton and neutron amplitudes reproduce \(Z\) and \(A-Z\), and the quadrupole vanishes. The two minor isotopes absent from these tables, \(^{124,126}\mathrm{Xe}\) (together about 0.18\% by number), retain their common-Helm response. Two-body terms and other operators are not added. The halo inputs, exposure, W form factor, window acceptance and resolution are unchanged. Nonzero proxy support samples Xe momentum transfers up to about 276 MeV in the candidate integral and, depending on the benchmark and halo, up to 340--443 MeV in the sideband. These endpoints indicate support, not where most of the rate lies or a range of validated amplitudes. The polynomial-times-Gaussian fits are evaluated as supplied; we have not independently established the accuracy of the relative proton and neutron amplitudes over this range, particularly in the higher-$q$ sideband. A check against the isoscalar spectrum or at $q=0$ cannot test their difference near cancellation. We therefore use shell-model Xe as one prescription for the finite-$q$ denominator, not as a calibrated correction to Helm. In particular, the sideband classification away from the central benchmark is conditional on these nuclear amplitudes as well as on the assumed detector migration and efficiency.

\begin{table}[!htbp]
\centering
\small
\setlength{\tabcolsep}{5pt}
\begin{tabular}{@{}llrrrl@{}}
\toprule
Halo & \((m_\chi,\delta)\) & Helm \(f_{\rm surv}\) & Shell \(f_{\rm surv}\) & Shell \(r_{\min}\) & Shell status \\
 & (GeV, keV) & (\%) & (\%) & & (plug-in / conditional) \\
\midrule
SHM & 500, 300   & 8.86 & 0.0155 & $-0.67299$ & Defined / defined \\
SHM & 1000, 300  & 8.41 & 0.0154 & $-0.67304$ & Defined / defined \\
SHM & 1100, 350  & 10.40 & --- / 0.0086 & $-0.67292$ & Iso fails / defined \\
Gaia proxy & 500, 300  & 15.39 & 0.0099 & $-0.67261$ & Defined / defined \\
Gaia proxy & 1000, 300 & 10.11 & 0.0116 & $-0.67284$ & Defined / defined \\
Gaia proxy & 1100, 350 & --- & --- & $-0.67255$ & Iso fails / iso fails \\
\bottomrule
\end{tabular}
\caption{Xe-only response comparison with common Helm held fixed for W. Single entries apply to both screens. Dashes denote undefined fractions, never zero; the Helm dash means no coupling direction passes, whereas ``Iso fails'' means an allowed minimum exists but the isoscalar reference fails. The minimizing directions for Helm and all underlying ratios are in \texttt{robustness\_results/xe\_response.csv}.}
\label{tab:xe-response}
\end{table}

For each shell-model benchmark the unmasked W-to-candidate minimum passes both screens. Thus the much smaller defined fractions in Table~\ref{tab:xe-response} cannot be attributed to a tighter mask. Where both Helm and shell-model fractions are defined, the shell-model isoscalar \(R\) is about three times higher and the minimum \(R\) is about 180--480 times lower, despite holding the W response fixed; the shifts reflect the coupling dependence of the candidate-window normalization and the reoptimized direction. The shell-model minimizing coupling shifts by about \(-0.0022\) in the cases with an allowed Helm minimum. At the highest SHM benchmark, shell-model \(T(r=1)\simeq2.95\) exceeds 2.327 but not 9. At the highest Gaia benchmark, the minimum of \(T\) drops from 13.73 (Helm) to 0.304 (shell model), while the shell-model \(T(r=1)\simeq19.86\) still exceeds both cuts. Doubling the energy-grid resolution leaves all statuses unchanged and changes defined fractions by at most \(2.7\times10^{-8}\) in absolute fraction units. The Xe response comparison across mass and splitting is limited to the three benchmarks; the matched Xe shape comparison in Fig.~\ref{fig:xe-spectrum} is carried out at the central benchmark, and the mass--splitting grid retains common Helm.

\FloatBarrier
\section{Single-benchmark diagnostic of the tungsten response}\label{app:w-diagnostic}

At the central SHM benchmark we hold the W proton radius and surface thickness fixed across the W variants. The factors $U(r_R)/U(r_W)$ and $1/D_X(r_R)$ in $V_X(r_R)/U(r_W)$ describe the cost of moving away from the W minimum and the Xe normalization, respectively. Both are evaluated at the model's own optimum, unlike the fixed-direction comparison in Sec.~\ref{sec:central}. For the $+1\%$ case the factors are 14.864 and 69.639 for Helm Xe, versus 1.00032 and 4.927 for shell-model Xe. The condition $V_X(r)\leq1.01V_X(r_R)$ holds on $[-0.554348,-0.361720]$ and $[-0.691174,-0.680915]$, respectively. These widths characterize the normalized prediction, not the intrinsic W dip or intervals inferred from data. Direct integration of isotope and multipole squares reproduces the matrix counts at every central allowed minimum to better than $3\times10^{-12}$ relative. The detailed factors and both screens are recorded in \texttt{benchmark\_xe\_w\_crosscheck.csv}.

\begin{figure}[!htbp]
\centering
\includegraphics[width=\textwidth]{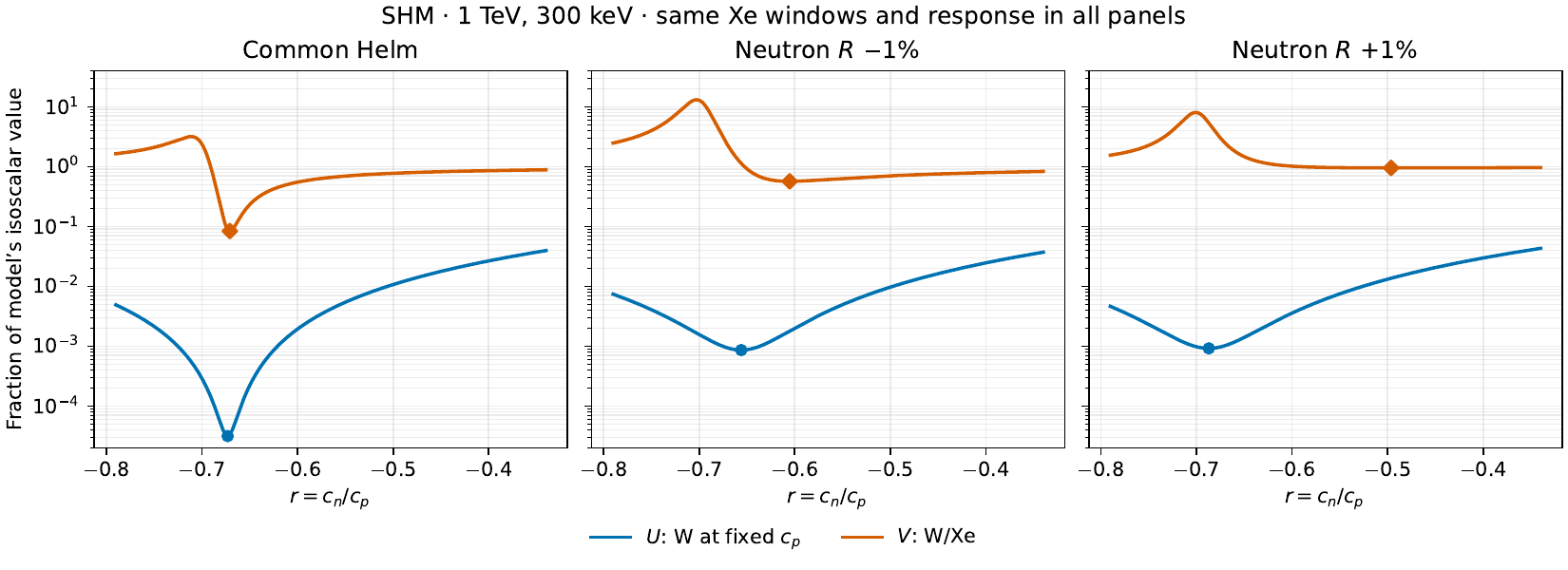}
\caption{Fixed-\(c_p\) tungsten fraction \(U(r)\) and Xe-normalized fraction \(V(r)\) at the single SHM benchmark with Helm Xe. Markers identify the two numerically determined minima for each response. The curves are shown on a restricted coupling interval. The pure-neutron direction is included in the minimization of \(V\), but not in that of \(U\), which is defined at fixed nonzero \(c_p\).}
\label{fig:w-minima}
\end{figure}

\begin{figure}[!htbp]
\centering
\includegraphics[width=0.92\textwidth]{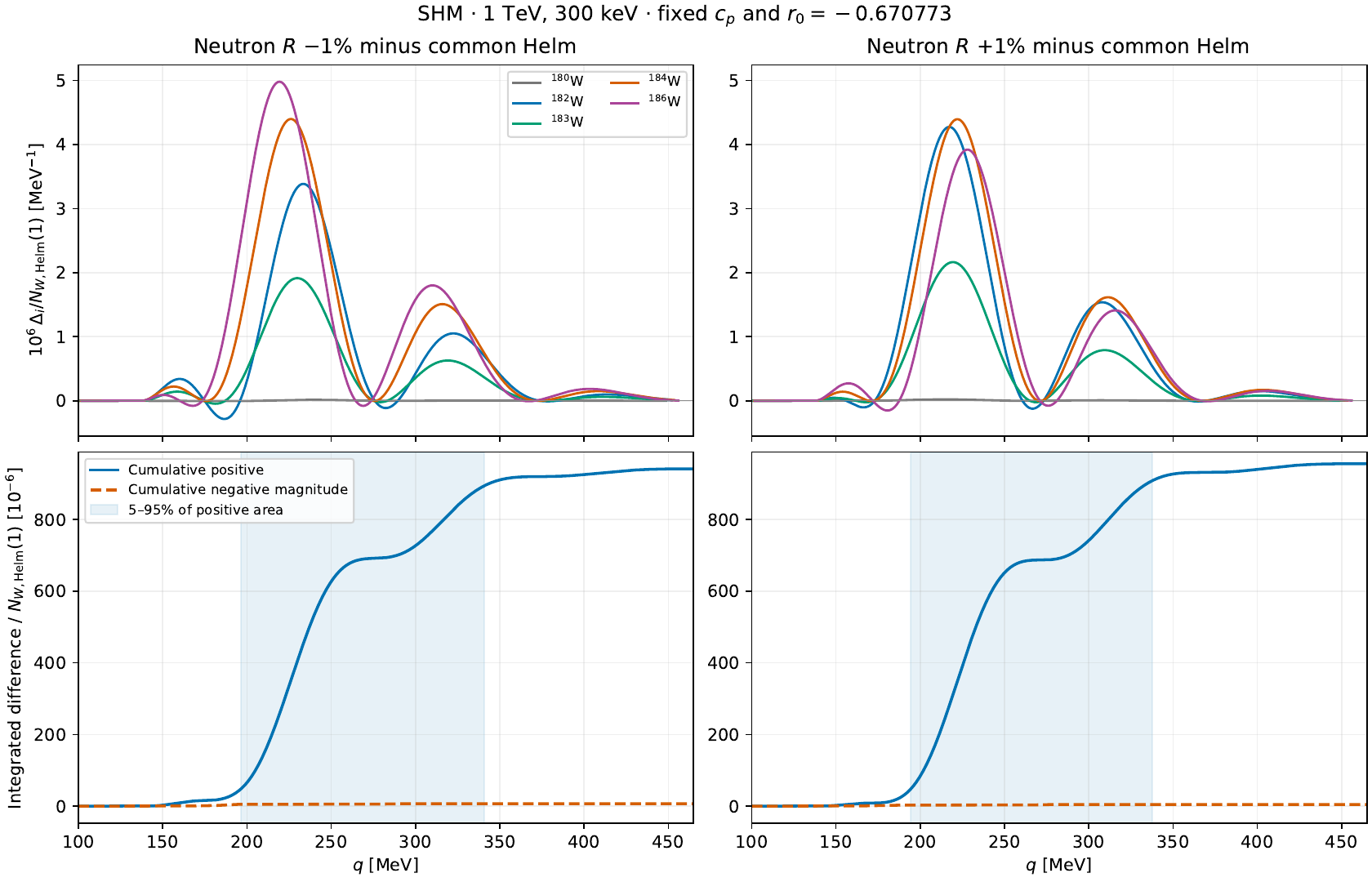}
\caption{Signed isotope differences in the W recoil spectra (top) and cumulative positive areas and negative magnitudes (bottom), all at fixed \(c_p\) and \(r_0\) and divided by the common-Helm W isoscalar rate. The shaded intervals enclose the central 90\% of the cumulative positive area, summed after splitting the signs isotope by isotope.}
\label{fig:w-momentum}
\end{figure}

\FloatBarrier
\paragraph{Recoil momenta and isotope contributions.} To identify which recoils change the W rate near the original minimum, we fix \(c_p\) and \(r_0=r_R^{\rm common\ Helm}=-0.670773\) in all spectra. We form the signed isotope differences \(\Delta_i(q)=dN_{{\rm W},i}^{\rm shifted}/dq-dN_{{\rm W},i}^{\rm Helm}/dq\), including natural isotope weights and the recoil-to-momentum Jacobian. We integrate positive and negative parts separately for each isotope before summing. The 5th--95th percentiles of the summed positive cumulative area (Fig.~\ref{fig:w-momentum}) are 196.2--340.9 MeV for \(-1\%\) and 194.4--337.5 MeV for \(+1\%\). Recoils at 200--275 MeV supply 66.5\% and 63.1\% of that positive area, respectively. These intervals describe recoils contributing to the change in rate near the original cancellation minimum, not the location of a minimum: the minimization is over \(r\), and the spectra are not evaluated at the reoptimized shifted couplings.

Integrated over momentum, the net increases divided by the common-Helm W isoscalar rate are \(9.3445\times10^{-4}\) and \(9.5102\times10^{-4}\). The isotope shares for \(^{180,182,183,184,186}\mathrm{W}\), in that order, are \((0.08,21.43,12.96,30.85,34.68)\%\) and \((0.14,28.53,14.87,30.60,25.87)\%\). Thus \(^{182}\mathrm W\) contributes alongside \(^{184}\mathrm W\) and \(^{186}\mathrm W\); together the three account for about 85--87\% of the net increase. Near the first peak (225--250 MeV bin), the positive area from \(^{182}\mathrm W\) is comparable to the areas from \(^{184}\mathrm W\) and \(^{186}\mathrm W\) in both variants. Momentum and recoil-energy integrals of the net change agree to better than \(2\times10^{-10}\) relative for these numerical grids.

\begin{figure}[!htbp]
\centering
\includegraphics[width=0.95\linewidth]{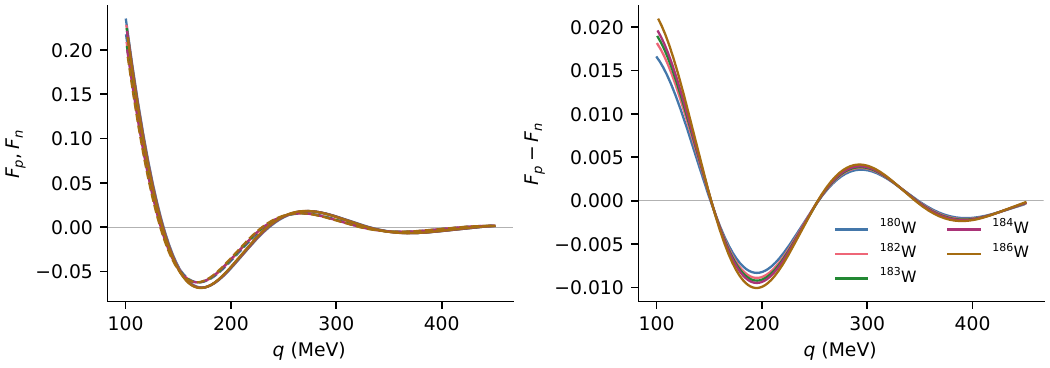}
\caption{HFB14 point-nucleon monopoles for the five natural tungsten isotopes. In the left panel, solid and dashed curves denote proton and neutron amplitudes for each color-coded isotope. The right panel shows the signed differences. The display is on the calculated recoil grids, truncated to the plotted interval. The independently evaluated $q=0$ normalization is not joined to the recoil-grid points.}
\label{fig:hfb-ff}
\end{figure}

\paragraph{Calculated W monopoles and independent checks still needed.} Figure~\ref{fig:hfb-ff} shows the signed proton and neutron form factors used in the HFB14 benchmark and their differences. They are calculated inputs, not measured densities or a validated laboratory elastic response. An independent comparison could use the separate Gogny D1S tables~\cite{Capote2009}; we did not evaluate D1S. Intrinsic deformed density multipoles cannot simply be used as laboratory elastic multipoles, and odd-$A$ contributions must be checked.

\FloatBarrier
\section{Phenomenological tests of the W monopole}\label{app:w-shape-tests}

\begin{figure}[!htbp]
\centering
\includegraphics[width=\linewidth]{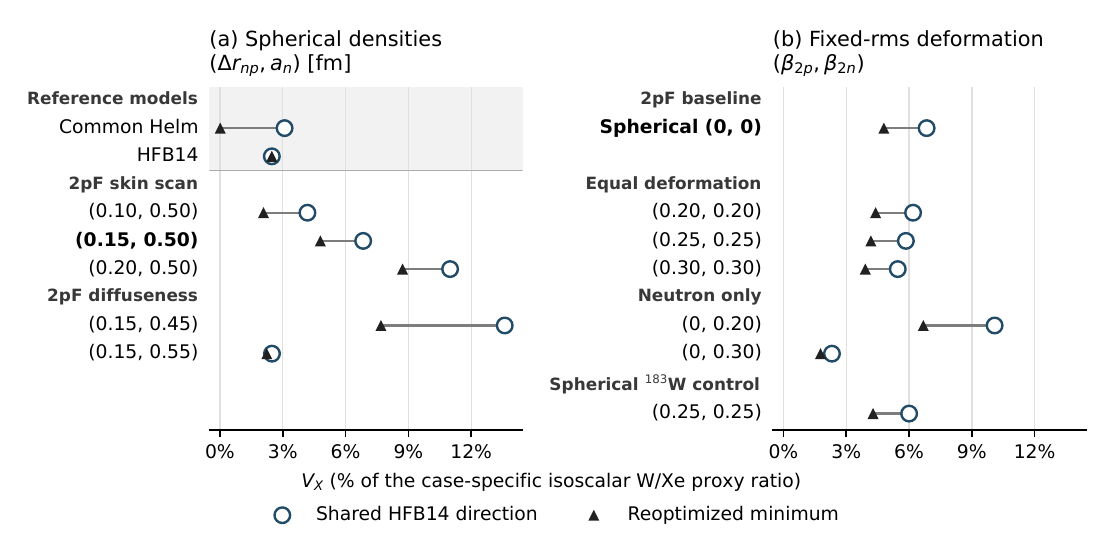}
\caption{W monopole sensitivity to alternative models at the central benchmark. (a) Common Helm and HFB14 references, followed by spherical 2pF scans of the neutron rms skin $\Delta r_{np}$ and neutron diffuseness $a_n$ (in fm). (b) Fixed-rms tests of the central 2pF model, grouped by equal proton and neutron deformations, neutron-only deformation, and an isotope control in which only $^{183}$W is kept spherical. All five isotopes remain in the sum. Open circles mark the shared HFB14 direction; filled triangles mark each scenario's reoptimized minimum. Connecting segments show the change due to reoptimization, not an error bar. Percentages refer to each case's own isoscalar W/Xe proxy ratio. These illustrative comparisons are neither calibrated nuclear-uncertainty intervals nor predictions of the physical W rate.}
\label{fig:w-shape-tests}
\end{figure}

Both tests use the central SHM benchmark ($m_\chi=1$ TeV, $\delta=300$ keV), the 30--600 keV W recoil window and the same shell-model Xe proxy. Neither sideband cut changes the comparisons. Figure~\ref{fig:w-shape-tests} reports $100V_X$ (percent of each model's own isoscalar Xe-normalized ratio), both at the common HFB14 optimum $c_n/c_p=-0.800584$ and after reoptimization for each W model. The normalization is not common across density models; these percentages are not absolute W rates.

\paragraph{Spherical two-parameter Fermi (2pF) densities.} We use isotope-specific measured charge radii~\cite{AngeliMarinova2013} to set approximate point-proton rms radii after subtracting finite-nucleon charge and Darwin--Foldy terms, omitting spin-orbit and other charge corrections. For each point-nucleon density $\rho_s(r)\propto[1+\exp((r-c_s)/a_s)]^{-1}$ (here $c_s$ is a half-density radius, not a coupling), we set $a_p=0.50$ fm and choose $c_p$ to match the point-proton rms radius. To set $c_n$, we specify illustrative neutron-minus-proton rms radii of $0.10$, $0.15$ and $0.20$ fm at $a_n=0.50$ fm, and vary $a_n$ to $0.45$ or $0.55$ fm at the $0.15$ fm skin. The 2pF densities are not calibrated to HFB14. At fixed $a_n=0.50$ fm, the three choices give $100V_X=4.18$--$10.99$ percent at the shared direction and $2.08$--$8.72$ percent after reoptimization. These are comparisons among selected models, not bounds on W.

\paragraph{Fixed-rms deformation stress test.} Starting with the central 2pF model ($0.15$ fm skin, $a_n=0.50$ fm), we stretch each point-nucleon density axially with scales $(e^{-t/2},e^{-t/2},e^t)$, where $t=\sqrt{5/(4\pi)}\,\beta_2$, and divide the scales by their rms over the three axes to preserve the point-nucleon rms radius. The parameter $\beta_2$ follows the surface convention only to first order. We first average the signed form factors over orientations to obtain their monopoles, then square the combined proton and neutron amplitude; we do not average squared intrinsic amplitudes. The trial shapes change the diagnostic even at fixed rms radii. The control with spherical $^{183}$W retains that isotope and sets only its trial deformations to zero. This is not a calculation of odd-neutron blocking or a second microscopic density model. Neither the trial neutron skins nor the trial deformations are measurements, priors, or uncertainty intervals. Neither test validates the physical W response or supports an LZ fit or CRESST exclusion.

\FloatBarrier
\section{Sideband efficiency and migration stress tests}\label{app:side-migration}

At $(m_\chi,\delta)=(1100\,\mathrm{GeV},350\,\mathrm{keV})$, we multiply the sideband migration probability by an energy-independent efficiency $0\leq\epsilon_{\rm SB}\leq1$, leaving the candidate acceptance unchanged. For a cut $T\leq T_{\rm cut}$, a given direction with $T_0>0$ at unit efficiency passes if $\epsilon_{\rm SB}\leq T_{\rm cut}/T_0$. Replacing the denominator by the maximum or minimum over coupling directions gives, respectively, the thresholds for all or at least one direction to pass. Thresholds above unity are outside the physical efficiency interval. We also repeat the integrals with the statistical term alone in the Gaussian width, and with that width and the reconstructed-energy mean shifted to $0.907E_R$ or $1.093E_R$ in all migration probabilities. These variations are stress tests, not detector calibrations or nuisance intervals.

For common Helm Xe in the standard SHM at unit efficiency, changing from the baseline to the statistical-only width raises the maximum $T$ from 2.298 to 2.560: the baseline does not cross the plug-in cut, but the narrower-width variant does. For the baseline SHM with shell-model Xe, the minimum and maximum are 0.396 and 4.792; all directions pass the plug-in cut up to $\epsilon_{\rm SB}\simeq0.486$, while the isoscalar reference passes up to $\epsilon_{\rm SB}\simeq0.790$. At unit efficiency the isoscalar reference fails this cut in all four shell-model SHM migration scenarios, whereas the HFB14 W optimum remains allowed in each. For the baseline Gaia proxy with common Helm Xe, at least one direction passes only up to $\epsilon_{\rm SB}\simeq0.170$ (plug-in) or $\simeq0.656$ (conditional). These are thresholds within the proxy, not estimates of LZ efficiency. The full crossed results for the two W models, two Xe responses, and three halo choices are given in the reproducibility files.

\FloatBarrier
\section{Kinematic stress test of the tungsten-response comparison}\label{app:hfb-extension}

\begin{figure}[!htbp]
\centering
\includegraphics[width=\linewidth]{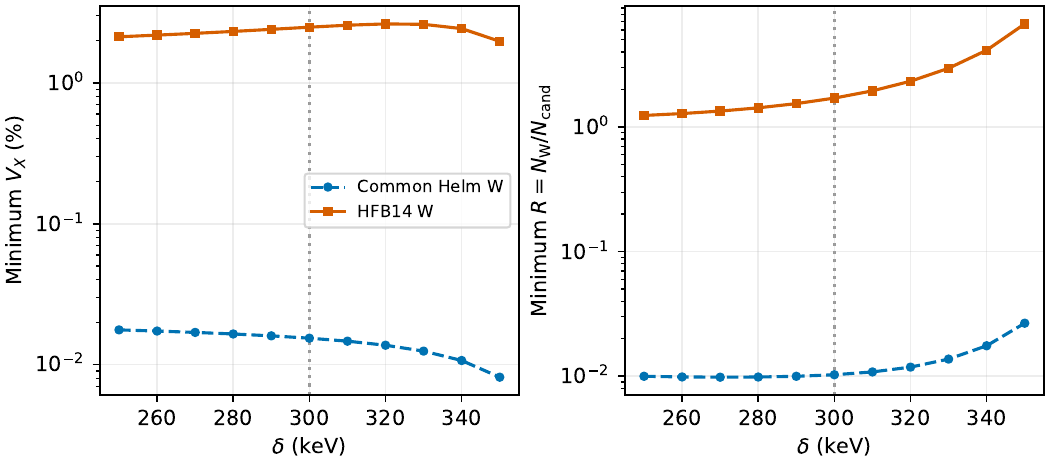}
\caption{Kinematic stress test at $m_\chi=1\,\mathrm{TeV}$ with shell-model Xe fixed and proxy exposures. Left: the unscreened $V_{\min}$, normalized to the isoscalar $R$ of each W model at each splitting. Right: the corresponding unscreened $R_{\min}=\min(N_{\rm W}/N_{\rm cand})$. Each minimum is optimized independently over the coupling direction. The dotted line marks the central benchmark. Lines connect sampled points as a guide; they are neither constraints nor uncertainty bands.}
\label{fig:hfb-extension}
\end{figure}

We retain shell-model Xe, the baseline windows and the standard SHM and use the same five HFB14 isotope monopoles at $(500\,\mathrm{GeV},300\,\mathrm{keV})$, $(1100\,\mathrm{GeV},350\,\mathrm{keV})$, and along $\delta=250$--$350\,\mathrm{keV}$ in 10 keV steps at $1\,\mathrm{TeV}$. At the lower-mass benchmark, common Helm and HFB14 give unscreened minima $R_{\min}=0.01698$ and 2.627 ($V_{\min}=0.01549\%$ and 2.335\%), respectively. At the higher-mass benchmark, the corresponding values are $R_{\min}=0.02317$ and 5.882 ($V_{\min}=0.00865\%$ and 2.105\%). HFB14 gives higher minima at every sampled point of the slice; $V_{\min}$ spans 1.97--2.61\% with HFB14 and 0.00814--0.01764\% with common Helm. These ranges summarize sampled points, not nuclear uncertainties. The $R$ and $V$ minima need not follow the same trend with splitting because the isoscalar ratio also varies (Fig.~\ref{fig:hfb-extension}).

Both proxy cuts retain the minimizing direction at every sampled point. At $\delta=350\,\mathrm{keV}$ for each of the two sampled masses at that splitting, the plug-in cut rejects the isoscalar direction, so $f_{\rm surv}$ is undefined although the unscreened reference in $V$ remains well defined. Increasing the recoil grids from 12,001 to 24,001 points changes the minimum ratios by less than $3\times10^{-7}$ relative, and direct sums of isotope-level amplitude squares confirm the optimized ratios. This extends the Helm--HFB14 comparison, not its validation.

\FloatBarrier
\section{Gaia-informed cutoff stress test}\label{app:gaia-cutoff}

At $(m_\chi,\delta)=(1100\,\mathrm{GeV},350\,\mathrm{keV})$ we hold the detector proxies fixed, retain common-Helm W, and compare both Xe prescriptions. Below the join $u_j=475\,\mathrm{km/s}$ we keep the digitized Galactic curve. Above the join we use $g(u)=g(u_j)[(u_c-u)/(u_c-u_j)]^p$ for $u_j<u<u_c$, and zero beyond $u_c$. The exponent $p\simeq2.78$ is fitted once at the nominal cutoff and held fixed. For each cutoff we renormalize the full curve and repeat the same isotropic boost at $247\,\mathrm{km/s}$. The nominal case reproduces the archived mean inverse speed. This isolates an extrapolation choice, not a Gaia error band or an HFB14 halo scan.

\begin{table}[!htbp]
\centering\small
\caption{Trial Galactic cutoff $u_c$ (km/s) and sideband diagnostics at the high-splitting benchmark. Each screen entry denotes whether any direction passes and whether the isoscalar reference passes, in that order. Dashes mark a rank-deficient candidate matrix omitted from full-direction optimization; its fixed isoscalar ratio can still be evaluated.}
\label{tab:gaia-cutoff}
\begin{tabular}{@{}rlrrrr@{}}
\toprule
$u_c$ & Xe & $T_{\min}$ & $T_{\rm iso}$ & Plug-in & Conditional \\
\midrule
500 & Helm  & ---   & 146.30 & --- & --- \\
500 & Shell & 4.109 & 89.04 & No / No & Yes / No \\
521.5 & Helm  & 13.727 & 14.21 & No / No & No / No \\
521.5 & Shell & 0.304 & 19.86 & Yes / No & Yes / No \\
550 & Helm  & 2.531 & 3.156 & No / No & Yes / Yes \\
550 & Shell & 0.334 & 5.443 & Yes / No & Yes / Yes \\
\bottomrule
\end{tabular}
\end{table}

At the lowest cutoff the lab support ends at $747\,\mathrm{km/s}$, allowing only $^{136}$Xe. With a common Helm amplitude this gives a rank-one candidate matrix, not a case of all directions being rejected by a screen. The shell-model proton/neutron amplitude ratio varies with momentum, so even this single isotope can generate a full-rank integrated matrix in that prescription. At the highest cutoff the conditional screen retains the isoscalar reference with both Xe models, making $f_{\rm surv}$ defined; the plug-in screen does not. These changes illustrate how the two Xe windows probe the high-speed tail differently. Doubling the recoil grid leaves all classifications unchanged and changes the finite tabulated ratios and archived extrema by less than 0.2\% relative. No change in the support or inference for real detector bins is implied.

\FloatBarrier

\FloatBarrier
\section{Detailed central-benchmark comparisons}\label{app:central-details}
\begin{table}[!htbp]
\centering\small
\caption{Central benchmark. $r_W$ minimizes $U$; $r_R$ minimizes $V_X$. The baseline proxy gives $V_X(r_R)=f_{\rm surv}$ under either screen. The W labels $\pm1\%$ refer only to its neutron diffraction radius.}
\label{tab:w-minima}
\begin{tabular}{@{}lrrrr@{}}
\toprule
 & & & \multicolumn{2}{c}{$V_X(r_R)$ (\%)} \\
\cmidrule(lr){4-5}
W & $r_W$ & $U(r_W)$ (\%) & Helm Xe & Shell Xe \\
\midrule
Common Helm & $-0.673075$ & 0.003155 & 8.410 & 0.01540 \\
RIPL-3 HFB14 & $-0.804541$ & 0.46848 & 50.8158 & 2.47850 \\
$-1\%$ & $-0.655967$ & 0.08627 & 56.851 & 0.41579 \\
$+1\%$ & $-0.686975$ & 0.09211 & 95.339 & 0.45397 \\
\bottomrule
\end{tabular}
\end{table}

For the $+1\%$ example, the Helm and shell-model optima of the normalized rate are $r_H=-0.496256$ and $r_S=-0.686054$. To separate the Xe response change from the change of optimum, first evaluate both models at $r_H$. The W fraction remains $1.3690\%$, whereas $D_X$ rises from $0.01436$ to $0.23705$. Thus $V_X$ falls from $95.339\%$ to $5.775\%$ without changing the coupling direction. Reoptimizing with shell-model Xe lowers it further to $0.454\%$. The reductions in $V_X$ along this path are factors of about 16.5 and 12.7. The first reduction in $R$ is instead a factor of about 5.48 (20.51 to 3.74), because the isoscalar references differ. These factors depend on the direction used for the swap. At the intrinsic W optimum, the same W fraction of $0.09211\%$ instead gives $V_H=536.2\%$ and $V_S=0.4541\%$ before reoptimization. Thus strong cancellation at fixed $c_p$ does not imply low rate after normalizing to Xe. A purely multiplicative change of the Xe integral cancels in $D_X$ and therefore in $V_X$; the isoscalar factor 3.013 in Table~\ref{tab:fixed-directions} cannot by itself explain the different normalized minima. Around the W dip in Fig.~\ref{fig:central-decomposition}, the common-Helm Xe candidate integral also nearly cancels, so its small denominator can undo the suppression in $U$. The shell-model integral remains larger relative to its own isoscalar value there, and $V_S$ consequently follows the W dip more closely. This explanation concerns the adopted finite-momentum responses and candidate weighting, not a universal ordering of Xe models.

\begin{table}[!htbp]
\centering\small
\caption{Fixed-direction comparison for the $+1\%$ W example. Each row uses the same $c_p$ and $r$ in both Xe calculations. $D_H$ and $D_S$ use the respective isoscalar candidate integrals, which themselves differ: $N_{{\rm cand},H}(1)/N_{{\rm cand},S}(1)=3.013$ for equal isoscalar couplings and exposure.}
\label{tab:fixed-directions}
\begin{tabular}{@{}lrrrrr@{}}
\toprule
Direction & $U$ (\%) & $D_H$ & $D_S$ & $V_H$ (\%) & $V_S$ (\%) \\
\midrule
Isoscalar & 100 & 1 & 1 & 100 & 100 \\
$r_W$ & 0.09211 & 0.0001718 & 0.20283 & 536.2 & 0.4541 \\
$r_H$ & 1.3690 & 0.01436 & 0.23705 & 95.339 & 5.775 \\
$r_S$ & 0.09214 & 0.0001798 & 0.20296 & 512.6 & 0.4540 \\
\bottomrule
\end{tabular}
\end{table}

We separately hold W fixed to the HFB14 monopole and change the Xe response (Table~\ref{tab:hfb-shared}). At the Helm-Xe optimum, $r_H=-0.947848$, the W fraction is $1.0962\%$, while the Xe fraction $D_X$ rises from 0.02157 to 0.17909 on switching the Xe response. At that fixed direction, $V_X$ falls from $50.816\%$ to $6.121\%$ and $R$ falls from 11.60 to 4.21. Reoptimizing at $r_S=-0.800584$ gives $V_{\min}=2.4785\%$ and $R_{\min}=1.70$. At the W-only optimum $r_W=-0.804541$, the same $U=0.46848\%$ gives $V_H=117.70\%$ and $V_S=2.4810\%$.

Doubling the recoil grid changes either optimized HFB14 percentage by less than $0.000003$ percentage points. This checks stability of the optimized statistic, not uniform convergence in coupling direction or accuracy of the nuclear model. Truncating the supplied radial grid at $13.4\,\mathrm{fm}$ shifts the optimized fractions by about 0.0051 (Helm Xe) and 0.000040 (shell Xe) percentage points, or about $0.010\%$ and $0.0016\%$ relative to their respective minima. Much of the difference in percentage points reflects the scale of the two minima; the two Xe denominators also weight different minimizing directions. This tests the supplied grid, not the unknown continuation. Direct isotope-wise amplitude squares check the matrix result. In Table~\ref{tab:hfb-shared}, $T$ depends on Xe only: changing $r$ changes the isotope and momentum weights, and the two Xe windows weight the recoil spectrum differently. The label $r_W$ selects a direction, not a W response in $T$.

\begin{table}[!htbp]
\centering\small
\caption{HFB14 W at the benchmark, evaluated at the same directions for both Xe models. $H$ and $S$ denote Helm and shell-model Xe. $T$ is the sideband-to-candidate proxy ratio; its values are not probabilities. $r_H$ and $r_S$ minimize the corresponding $V_X$, while $r_W$ minimizes $U$ at fixed $c_p$.}
\label{tab:hfb-shared}
\begin{tabular}{@{}lrrrrrr@{}}
\toprule
Direction & $r$ & $U$ (\%) & $V_H$ (\%) & $V_S$ (\%) & $T_H$ & $T_S$ \\
\midrule
Isoscalar & 1.000000 & 100.00000 & 100.00000 & 100.00000 & 0.7141 & 1.0240 \\
$r_W$ & -0.804541 & 0.46848 & 117.70465 & 2.48099 & 0.7787 & 0.3298 \\
$r_H$ & -0.947848 & 1.09620 & 50.81576 & 6.12103 & 0.7434 & 0.4357 \\
$r_S$ & -0.800584 & 0.46896 & 126.87450 & 2.47850 & 0.7810 & 0.3278 \\
\bottomrule
\end{tabular}
\end{table}

\paragraph{From the diagnostic to a data analysis.} The quadratic-form representation also gives an exact comparison for fixed coupling directions. For two positive-definite candidate matrices $C_A$ and $C_B$ at common particle and halo parameters, define $\widehat C_i=C_i/(c_{\rm iso}^{\mathsf T}C_i c_{\rm iso})$ with $c_{\rm iso}=(1,1)^{\mathsf T}$. If the W response is fixed and nonzero in the direction $c$, the two isoscalar-normalized rate ratios obey
\begin{equation}
\lambda_{\min}(\widehat C_B,\widehat C_A)
\;\le\;\frac{V_A(c)}{V_B(c)}
=\frac{c^{\mathsf T}\widehat C_B c}{c^{\mathsf T}\widehat C_A c}
\;\le\;\lambda_{\max}(\widehat C_B,\widehat C_A),
\end{equation}
where $\lambda$ are generalized eigenvalues. This follows from the Rayleigh quotient and concerns the spread between two specified response models, not an error bar. It does not compare screened minima directly if the two screens select different directions. For a detector-level comparison one would instead propagate the proton--neutron signal matrices through each detector's response, use the same microscopic coupling vector in both targets, and include the resulting signal expectations in an event or binned likelihood with backgrounds. An experimental confidence statement would require calibrated nuisance inputs, a specified test statistic, and coverage checks if applicable. Neither the digitized isoscalar template nor the window counts used here supply those ingredients.

\FloatBarrier
\section{Extended window, screening, and halo checks}\label{app:extended-proxies}
\subsection{Sideband prescriptions and the Gaia-informed proxy}\label{app:proxy-methods}

The zero reported high-energy sideband events refer to the LZ $S1_c$--$S2_c$ region, not a separately measured count in our energy interval~\cite{LZ2026,Rodd2026}. We assign this count to the energy proxy only as a sensitivity test. The proxy ratios $R$ and $T$ are ratios of signal means, not observed counts or measures of significance.

\paragraph{Fixed-normalization plug-in screen.} With zero assumed sideband background and zero counts, the one-sided 90\% Poisson upper mean is $-\ln 0.10=2.3026$~\cite{Garwood1936}. We use the background expectation of $0.0106$ in the candidate-containing projection bin $500<S1_c<600\,\mathrm{phd}$ of Ref.~\cite{Rodd2026} as a proxy, not as an independent background estimate for our window. Fixing the candidate signal mean to $1-0.0106=0.9894$ gives $T_{\rm cut}=2.3026/0.9894\simeq2.3273$. This does not propagate the normalization uncertainty or supply a joint 90\% limit.

\paragraph{Count-only conditional screen.} With independent Poisson counts and negligible backgrounds in both bins, conditioning on a total of one gives sideband probability $T/(1+T)$~\cite{PrzyborowskiWilenski1940}. The probability of zero sideband counts is then $1/(1+T)$, so requiring at least 0.10 gives $T_{\rm cut}=9$. Conditioning removes the normalization under these assumptions, unlike the plug-in prescription. Neither construction calibrates the mapping or sideband efficiency. Table~\ref{tab:screen-summary} compares the prescriptions.

\paragraph{Illustrative profile.} With a candidate signal mean $a\ge0$, fixed backgrounds $b_c,b_s$, and observed counts $(1,0)$, the two-bin Poisson likelihood and its profiled normalization are~\cite{Cowan2011}
\begin{equation}
L(a,T)=(a+b_c)e^{-(1+T)a-b_c-b_s},\qquad
\widehat a(T)=\max\{0,(1+T)^{-1}-b_c\}.
\label{eq:toy}
\end{equation}
Relative to $T=0$, the profile likelihood is $1/(1+T)$ when $b_c=0$; the constant sideband-background term cancels. For $b_c=0.0106$ it is 0.308 at the plug-in cut and 0.110 at the conditional cut, versus 0.301 and 0.100 at $b_c=0$. At $T=13.73$ (the minimum in the high-splitting Gaia/common-Helm example), the values for $b_c=0,0.0106,0.10$ are 0.068, 0.079 and 0.246, respectively. The last background is a stress test. These ratios are neither $p$-values nor new cuts.

\paragraph{Gaia-informed speed proxy.} We digitize the blue median Galactic-frame speed distribution from Fig.~1 of Das et al.~\cite{Das2026}. Above $475\,\mathrm{km/s}$ we match a tail proportional to $(521.5\,\mathrm{km/s}-u)^{2.78}$, with the exponent fitted over $450$--$475\,\mathrm{km/s}$ (rounded here) and a cutoff at $521.5\,\mathrm{km/s}$. We normalize the Galactic distribution, assume isotropy for the boost at $247\,\mathrm{km/s}$, and interpolate the lab-frame mean inverse speed, setting it to zero beyond its support. This is not a halo uncertainty band.

\subsection{Sensitivity to the tungsten recoil window}\label{sec:w-window}

\begin{figure}[!htbp]
\centering
\includegraphics[width=\linewidth]{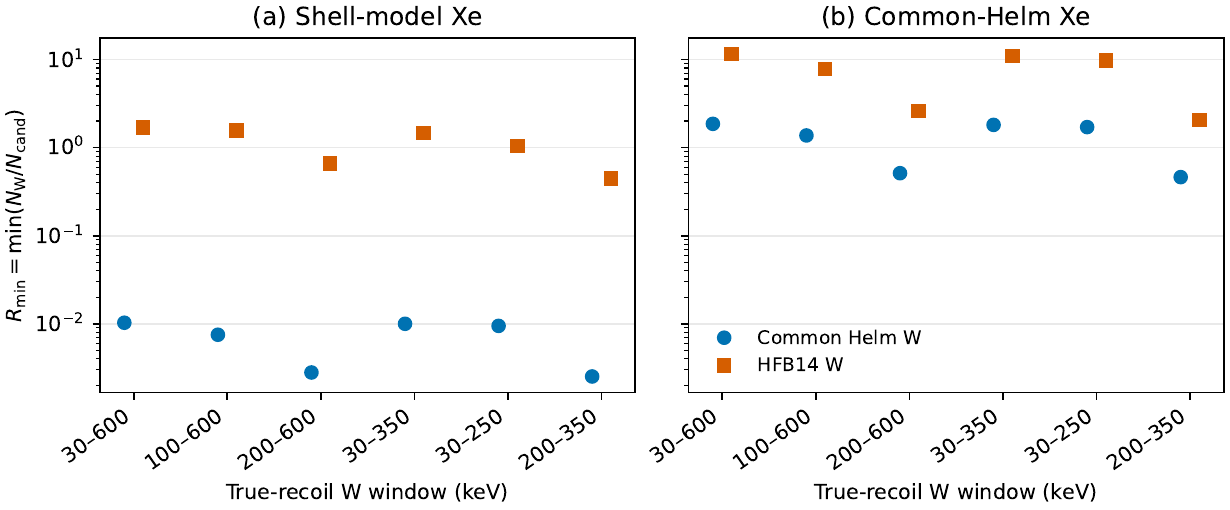}
\caption{Unscreened $R_{\min}$ at the central SHM benchmark for six true-recoil W windows and two fixed Xe prescriptions. The panels share a logarithmic vertical scale. The HFB14--common-Helm separation persists across the tested windows for both Xe prescriptions but is smaller for common-Helm Xe. The windows are overlapping categories, not samples along a continuous axis. The plotted points are proxy model predictions, not measured counts or limits.}
\label{fig:w-window}
\end{figure}

At the central SHM benchmark we vary the true-recoil W window at fixed one tonne-year exposure and unit acceptance within each interval. For each of the two Xe responses we hold the Xe windows and detector proxies fixed. Table~\ref{tab:w-window} reports $R_{\min}$, $R_{\rm iso}$, and $V_{\min}$ for each W model. HFB14 gives higher minima in both $R$ and $V$ in every tested interval with either Xe response. However, the size of the contrast depends strongly on Xe: across these windows the HFB14-to-common-Helm ratio of $R_{\min}$ is about 110--234 with shell-model Xe and 4.44--6.23 with common-Helm Xe (Fig.~\ref{fig:w-window}). These are ranges over tested settings, not uncertainty intervals. They show that the ordering survives this Xe swap, not that the minima are insensitive to the window or that the nuclear models are matched.

Both proxy cuts retain each optimum and its isoscalar reference. Repeating the integrations with 24,001 rather than 12,001 recoil points changes $R_{\min}$, $R_{\rm iso}$, and $V_{\min}$ by less than $10^{-6}$ in relative terms; direct isotope-level amplitude squares also reproduce $R_{\min}$. The W windows are stress tests, not detector thresholds or a CRESST analysis.

\begin{table}[!htbp]
\centering\small
\caption{Central SHM benchmark, true-recoil W-window variation for both Xe responses. $R_{\rm iso}$ is $R$ at $r=1$. The percentage is $100R_{\min}/R_{\rm iso}$, up to rounding. For a given Xe response, compare $R_{\min}$ across rows for the change in the unnormalized ratio, and $V_{\min}$ for suppression relative to the model- and window-specific isoscalar reference. H and HFB denote common Helm W and HFB14 W, respectively.}
\label{tab:w-window}
\begin{tabular}{@{}lrrrrrr@{}}
\toprule
 & \multicolumn{2}{c}{$R_{\min}$} & \multicolumn{2}{c}{$R_{\rm iso}$} & \multicolumn{2}{c}{$V_{\min}$ (\%)} \\
\cmidrule(lr){2-3}\cmidrule(lr){4-5}\cmidrule(l){6-7}
W window (keV) & H & HFB & H & HFB & H & HFB \\
\midrule
\multicolumn{7}{@{}l}{\textit{Shell-model Xe}} \\
30--600  & 0.0102783 & 1.70433 & 66.7271 & 68.7646 & 0.0154035 & 2.47850 \\
100--600 & 0.00751027 & 1.56433 & 48.9002 & 50.3580 & 0.0153584 & 3.10643 \\
200--600 & 0.00279942 & 0.655938 & 18.2492 & 19.2832 & 0.0153399 & 3.40161 \\
30--350  & 0.0100018 & 1.47399 & 64.9296 & 66.2037 & 0.0154040 & 2.22645 \\
30--250  & 0.00946817 & 1.04341 & 61.4362 & 62.6209 & 0.0154114 & 1.66623 \\
200--350 & 0.00252259 & 0.443261 & 16.4517 & 16.7223 & 0.0153333 & 2.65072 \\
\addlinespace
\multicolumn{7}{@{}l}{\textit{Common-Helm Xe}} \\
30--600  & 1.86254 & 11.5973 & 22.1460 & 22.8222 & 8.41025 & 50.8158 \\
100--600 & 1.37455 & 7.81678 & 16.2295 & 16.7133 & 8.46945 & 46.7699 \\
200--600 & 0.512564 & 2.59433 & 6.05673 & 6.39988 & 8.46271 & 40.5371 \\
30--350  & 1.81267 & 10.9457 & 21.5495 & 21.9723 & 8.41167 & 49.8160 \\
30--250  & 1.71055 & 9.73242 & 20.3900 & 20.7832 & 8.38917 & 46.8283 \\
200--350 & 0.462651 & 2.05403 & 5.46016 & 5.54995 & 8.47321 & 37.0098 \\
\bottomrule
\end{tabular}
\end{table}

\paragraph{Separate Xe-window check.} With the W window fixed to $30$--$600\,\mathrm{keV}$ at the same benchmark, we vary the Xe candidate bounds, migration width and acceptance tilt in 36 settings. The paired ratio of independently optimized HFB14-W to Helm-W minima spans 156--176 for shell-model Xe and 5.93--6.63 for common-Helm Xe. Both cuts retain the minima and isoscalar directions in all settings (Sec.~\ref{sec:xe-window}, Table~\ref{tab:xe-hfb-window}). The two window tests do not vary Xe and W jointly.

With the baseline windows restored, HFB14 gives higher unscreened minima in both $R$ and $V$ than common Helm at every sampled splitting on the $m_\chi=1\,\mathrm{TeV}$ slice (Appendix~\ref{app:hfb-extension}, Fig.~\ref{fig:hfb-extension}).

\FloatBarrier
\subsection{Xe recoil spectrum and composition of the candidate integral}

In common Helm, the proton and neutron amplitudes share the same momentum dependence within each isotope. Near $r=-Z/(A-Z)$ the cancellation is therefore independent of momentum for that isotope. In the shell-model response the monopole proton and neutron amplitudes are different combinations of the isoscalar and isovector form factors; their relative size depends on momentum, so this factorization need not hold. The additional $^{131}$Xe quadrupole contributes as a separate square, not an interference with the monopole. These differences can leave a much larger candidate integral for non-isoscalar couplings even though the shell-model candidate integral is smaller at the isoscalar direction.

\begin{figure}[!htbp]
\centering
\includegraphics[width=0.87\linewidth]{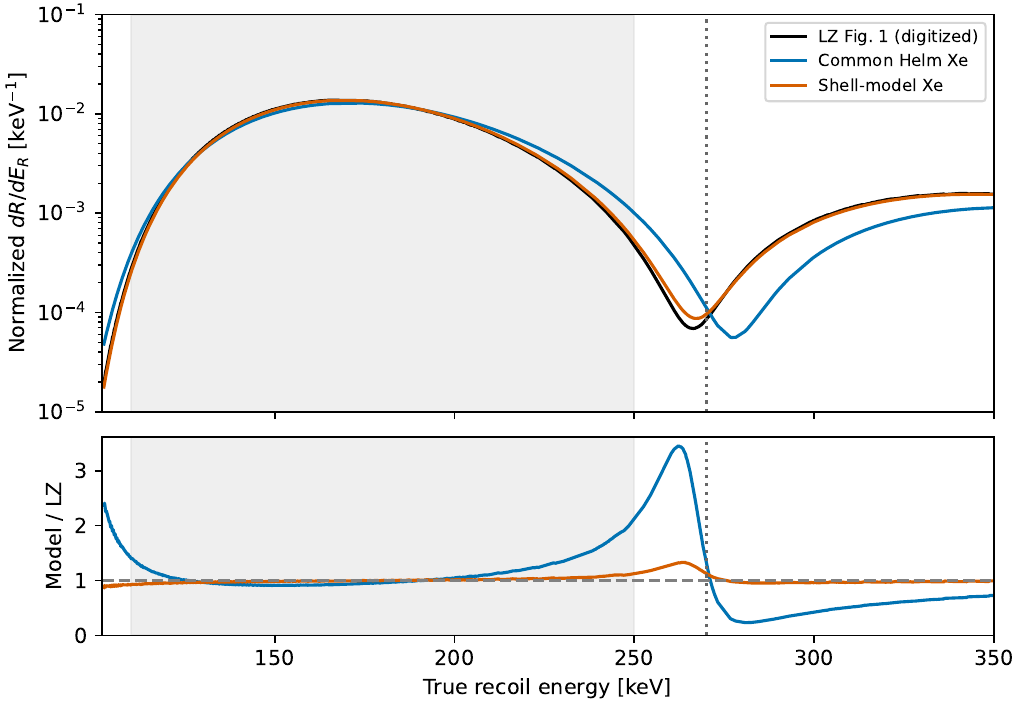}
\caption{Matched shape comparison at the central isoscalar benchmark. The gray band is the common normalization interval (110--250 keV); the dotted line at 270 keV marks the candidate proxy's upper reconstructed-energy boundary for orientation only. No acceptance or migration is applied in either panel. The digitized LZ line is a signal template, not measured counts.}
\label{fig:xe-spectrum}
\end{figure}

We compare the two Xe spectra with the digitized template in Fig.~1 of Ref.~\cite{LZ2026} at the same isoscalar 1 TeV, 300 keV point (Fig.~\ref{fig:xe-spectrum}). All three are in true recoil energy and normalized individually over 110--250 keV, without applying acceptance or smearing. Around the candidate edge, the integrated model-to-template shape ratios over 255--275 keV are 2.34 (Helm) and 1.20 (shell model). At 260 keV the ratios are 3.28 and 1.28, respectively. Replacing the Xe response while holding the halo and kinematics fixed thus reduces the mismatch in this interval. The remaining difference is not an acceptance measurement. Nor does agreement in an isoscalar shape constrain the near-cancellation response: the template does not test the isovector amplitude or the absolute rate.

In the separate \emph{accepted} $N_{\rm cand}$ integral, the same four directions give the momentum and isotope shares in Table~\ref{tab:xe-shares}. At $r_W$, for example, the shell-model fraction from $q=250$--275 MeV is 27.1\%, compared with 2.3\% for Helm; the $^{129}$Xe share drops from 59.8\% to 16.6\%, while $^{132}$Xe supplies 28.9\% in the shell model. Moreover, the fixed-coupling total $N_{{\rm cand},S}(r_W)/N_{{\rm cand},H}(r_W)$ is about 392, so these are changes in the composition of substantially different totals, not just redistribution within a fixed total. The accompanying CSV gives both counts in common kernel units and shares for every isotope and momentum bin. No part of the LZ template is substituted into these integrals.

\begin{table}[!htbp]
\centering\small
\caption{Selected shares (percent of the total accepted $N_{\rm cand}$) for the common fixed directions. The two momentum columns in each pair cover 200--225 and 250--275 MeV, respectively. The omitted 225--250 MeV bin contributes 59.7--69.2\% across the eight cases; the other omitted bins together contribute less than 0.5\% in each case. The isotope columns select $^{129}$Xe and $^{132}$Xe as examples, summed over all momenta.}
\label{tab:xe-shares}
\setlength{\tabcolsep}{4pt}
\begin{tabular}{@{}lrrrrrrrr@{}}
\toprule
 & \multicolumn{2}{c}{Helm: $q$ bins} & \multicolumn{2}{c}{Shell: $q$ bins} & \multicolumn{2}{c}{Helm: Xe isotope} & \multicolumn{2}{c}{Shell: Xe isotope} \\
\cmidrule(lr){2-3}\cmidrule(lr){4-5}\cmidrule(lr){6-7}\cmidrule(lr){8-9}
 & 200--225 & 250--275 & 200--225 & 250--275 & 129 & 132 & 129 & 132 \\
\midrule
Isoscalar & 32.7 & 2.3 & 38.4 & 1.5 & 27.9 & 26.8 & 29.5 & 26.0 \\
$r_W$ & 33.4 & 2.3 & 6.7 & 27.1 & 59.8 & 1.5 & 16.6 & 28.9 \\
$r_H$ & 32.9 & 2.3 & 12.5 & 18.3 & 32.8 & 25.0 & 19.7 & 28.5 \\
$r_S$ & 33.5 & 2.3 & 6.7 & 27.0 & 60.4 & 2.0 & 16.6 & 28.9 \\
\bottomrule
\end{tabular}
\end{table}

\FloatBarrier
\subsection{Sensitivity to the candidate-window proxy}\label{sec:xe-window}

We test 36 combinations at the central SHM point with the W true-recoil window fixed to $30$--$600\,\mathrm{keV}$, crossing four reconstructed candidate windows (225--270, 215--270, 235--270, and 225--260 keV) with three Gaussian width scales (0.8, 1.0, 1.2) and three candidate acceptance tilts ($t=-0.2,0,+0.2$). We keep the digitized ROI acceptance as the baseline in every case and tilt the derived candidate acceptance by multiplying it by $1+t\,\mathrm{clip}[2(E_R-180\,\mathrm{keV})/(120\,\mathrm{keV})-1,-1,1]$, capping the resulting acceptance at one. The ROI and sideband window boundaries are unchanged; the resolution scale enters the migration probabilities in all Xe windows. We keep the unit sideband-efficiency factor fixed. These inputs are proxy deformations, not measured calibration errors or confidence intervals. We retain the two screen thresholds as diagnostic conventions even though varying the candidate proxy does not provide a new experimental background or candidate normalization.

\begin{table}[!htbp]
\centering\small
\caption{Ranges of $f_{\rm surv}$ (percent) for Helm-based W across the 36 tested settings at the central SHM benchmark. Values agree between the two screens in every setting. The spread describes only the chosen variations.}
\label{tab:window-stress}
\begin{tabular}{@{}lrr@{}}
\toprule
W response & Helm Xe & Shell-model Xe \\
\midrule
Common Helm & 7.99--8.75 & 0.0093--0.0235 \\
$-1\%$ neutron radius & 55.50--57.92 & 0.254--0.628 \\
$+1\%$ neutron radius & 94.24--96.13 & 0.273--0.697 \\
\bottomrule
\end{tabular}
\end{table}

The isoscalar direction and the unmasked minimum pass both cuts throughout the tested set, although some other directions fail the plug-in cut with shell-model Xe ($T_{\max}$ reaches 3.55). In the $+1\%$ W example, moving just the lower candidate edge to 235 keV gives 94.97\% versus 0.377\%; moving just the upper edge to 260 keV gives 95.48\% versus 0.499\%. Thus the Xe-model contrast persists within these tests without implying robustness to an arbitrary detector model. Grid doubling preserves all reported statuses and changes fractions by less than $7\times10^{-8}$ in absolute fraction units.
We also apply the same 36 Xe settings to HFB14 W and compare with common-Helm W setting by setting (Table~\ref{tab:xe-hfb-window}). Both screens retain the isoscalar and minimizing directions in every case. With shell-model Xe the plug-in screen nonetheless rejects some other directions in 13 of the 36 settings. The paired HFB14/common-Helm ratio of optimized $R_{\min}$ values spans 156--176 with shell-model Xe and 5.93--6.63 with common-Helm Xe. Thus the ordering does not require shell-model Xe, but the size of the contrast depends on the Xe prescription. This is a separate test at fixed W window, not a joint variation of both windows or a detector uncertainty estimate. Grid doubling retains all screen statuses and changes $R_{\min}$, $R_{\rm iso}$ and $V_{\min}$ by less than $1.1\times10^{-6}$ relative.

\begin{table}[!htbp]
\centering\small
\caption{Crossed Xe-proxy stress test at the central SHM benchmark with the W true-recoil window fixed to $30$--$600\,\mathrm{keV}$. Each range spans 36 Xe settings. Both screens retain all reported minima and isoscalar references, so $V_{\min}=f_{\rm surv}$ here. Extrema in different columns need not occur at the same setting.}
\label{tab:xe-hfb-window}
\begin{tabular}{@{}llrrr@{}}
\toprule
Xe response & W response & $R_{\min}$ & $R_{\rm iso}$ & $V_{\min}$ (\%) \\
\midrule
Common Helm & Common Helm & 1.117--3.397 & 12.76--42.49 & 7.994--8.753 \\
Common Helm & HFB14 & 6.617--22.53 & 13.15--43.79 & 50.33--51.45 \\
Shell model & Common Helm & 0.007771--0.01449 & 36.20--139.33 & 0.009316--0.02349 \\
Shell model & HFB14 & 1.302--2.422 & 37.30--143.59 & 1.410--4.010 \\
\bottomrule
\end{tabular}
\end{table}

\FloatBarrier
\begin{table}[!htbp]
\centering\small
\caption{Effect of the two proxy screens on selected results. Agreement of the reported minimum does not imply identical allowed sets.}
\label{tab:screen-summary}
\begin{tabular}{@{}p{0.29\linewidth}p{0.31\linewidth}p{0.32\linewidth}@{}}
\toprule
Test & Plug-in ($T\le2.3273$) & Conditional ($T\le9$) \\
\midrule
Central SHM, baseline windows & All directions retained for both Xe models & Same $R_{\min}$ and $f_{\rm surv}$ \\
36 Xe-proxy settings, central SHM & Minima and isoscalar references pass; some shell-Xe directions fail in 13 settings & All directions retained; same minima and fractions \\
SHM, $1100$ GeV and $350$ keV, shell Xe with Helm W & An allowed minimum exists; the isoscalar reference fails & The same minimum survives and the reference passes; $f_{\rm surv}$ is defined \\
\bottomrule
\end{tabular}
\end{table}

\subsection{Secondary benchmarks: sideband screening with fixed common-Helm responses}

\begin{figure}[!htbp]
\centering
\includegraphics[width=\linewidth]{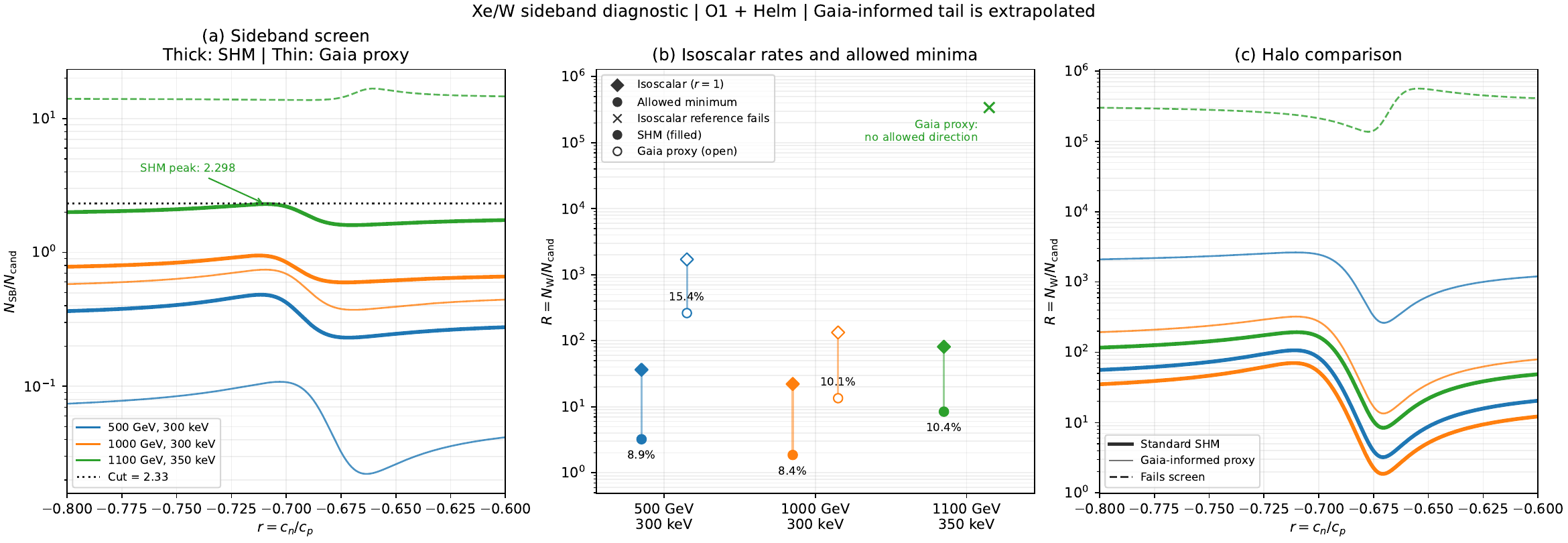}
\caption{Xe/W rate comparison for spin-independent inelastic scattering in the \(\mathcal O_1\) common-Helm approximation at unit sideband efficiency. \textbf{(a)} LZ sideband-to-candidate signal-count ratio. The horizontal line is the plug-in cut (2.327); the companion calculation uses the conditional cut (9). For the 1100 GeV, 350 keV benchmark, the thick green SHM curve has a global maximum of 2.298 near \(r=-0.70955\), below the plug-in cut. The thin dashed green curve above the cut is the Gaia-informed proxy. \textbf{(b)} Isoscalar ratios (diamonds), allowed minima (circles), and surviving fractions; filled and open markers distinguish the SHM and Gaia-informed proxy. The cross marks the unscreened isoscalar ratio for the Gaia-proxy benchmark at 1100 GeV, 350 keV: no direction passes and the fraction is undefined. \textbf{(c)} LZ-normalized tungsten rates near the interference dip. In (a) and (c), thick (thin) curves show the SHM (Gaia proxy) and dashed segments fail the screen. The steep Gaia-proxy feature near \(r=-0.66\) is present before masking. The Gaia-informed high-speed tail is extrapolated. These are predicted rate ratios, not detector-level exclusions.}
\label{fig:diagnostic}
\end{figure}

At unit assumed sideband efficiency, standard SHM passes both screens for all directions of all three common-Helm benchmarks. At 1100 GeV and 350 keV it approaches but does not cross the plug-in threshold: the thick green SHM curve in Fig.~\ref{fig:diagnostic}(a) spans \(T\simeq 1.599\)--\(2.298\), with its maximum near \(r=-0.70955\), about 1.25\% below 2.327. A small increase in the assumed sideband background or the fixed candidate signal normalization could lower the plug-in threshold enough for some directions near the peak to fail the screen. For example, a hypothetical cut at 2.2 rejects directions near the peak but leaves both the isoscalar direction \(r=1\) (\(T=1.864\), outside the plotted zoom) and the direction that minimizes the LZ-normalized tungsten rate in Table~\ref{tab:benchmarks} (\(T\simeq1.599\)) allowed. This pilot does not quantify the uncertainty in the screening decision. The 500 GeV benchmark in SHM has maximum \(T=0.483\). In Fig.~\ref{fig:diagnostic}(a), the thin dashed green curve above the threshold is the Gaia-informed proxy, not standard SHM. In the Gaia-informed proxy, the first two benchmarks pass both screens for all directions. For the 1100 GeV, 350 keV benchmark, the minimum sideband ratio over all coupling directions is 13.73, above both thresholds (2.327 and 9). No coupling direction is therefore allowed in that proxy, and \(f_{\rm surv}\) is undefined. These statements concern the sideband proxy only. In a separate cutoff-only stress test (SHM, \(v_{\rm esc}=520\,\mathrm{km/s}\)), T for the third benchmark spans 4.943--5.600, so it fails the plug-in screen but passes the conditional one (\(f_{\rm surv}\) = 26.8\% in the latter). Thus threshold choice can change which points survive, even though it does not do so for the two halos plotted at these benchmarks and this acceptance. With the assumed constant efficiency, T scales linearly with that efficiency; no detector-level acceptance is inferred here.

\begin{table}[htbp]
\centering
\small
\caption{Tungsten-to-LZ signal-count ratios and expected tungsten counts for the benchmark points. Both \(R_{\rm iso}=R(r=1)\) and \(R_{\min}=\min_{r:\,T(r)\le T_{\rm cut}} R(r)\) are dimensionless; they are the isoscalar ratio and the sideband-allowed minimum, respectively. The last column gives \(N_{\rm W}=0.9894\,R\) at those two coupling directions, with the LZ candidate-window signal fixed to \(N_{\rm cand}=0.9894\) separately for each direction and halo in the plug-in calculation. The exposure is one tonne-year of elemental tungsten at unit efficiency over 30--600 keV. A dash indicates that an allowed value cannot be reported. For the 1100 GeV, 350 keV Gaia-proxy benchmark, no coupling direction passes the screen. The tabulated \(R_{\rm iso}\) is an unscreened reference only, so neither an allowed isoscalar count nor a minimum count is reported.}
\label{tab:benchmarks}
\begin{tabular}{@{}llrrrr@{}}
\toprule
$m_\chi$ (GeV), $\delta$ (keV) & Halo & $R_{\rm iso}$ & $R_{\min}$ & $f_{\rm surv}$ & Plug-in $N_{\rm W}$ (iso, min) \\
\midrule
500, 300 & SHM & 36.36 & 3.221 & 8.86\% & 35.97, 3.187 \\
1000, 300 & SHM & 22.15 & 1.863 & 8.41\% & 21.91, 1.843 \\
1100, 350 & SHM & 81.12 & 8.434 & 10.40\% & 80.26, 8.345 \\
500, 300 & Gaia proxy & 1704.47 & 262.33 & 15.39\% & 1686, 259.6 \\
1000, 300 & Gaia proxy & 133.40 & 13.49 & 10.11\% & 132.0, 13.34 \\
1100, 350 & Gaia proxy & $3.40\times10^5$ (fails) & --- & --- & --- \\
\bottomrule
\end{tabular}
\end{table}

The counts in Table~\ref{tab:benchmarks} are not CRESST yields or predictions at fixed microscopic coupling, and the conditional test does not determine their absolute normalization.

\subsection{Scan over mass and inelastic splitting}\label{sec:shm-grid}

We extend the benchmark calculation to a Cartesian grid of 272 points, varying \(m_\chi\) from 400 to 1200 GeV in steps of 50 GeV and \(\delta\) from 250 to 400 keV in steps of 10 keV. The SHM, common Helm response in both targets, windows, and efficiencies are held fixed. The grid tests dependence on mass and splitting, not on the nuclear response; we test the latter separately at the benchmarks. This grid was not repeated with HFB14. At each point we recompute the xenon and tungsten responses, minimize the LZ-normalized tungsten rate over the coupling directions allowed by each screen, and compare it with the corresponding isoscalar rate only when that reference is valid and passes the screen.

\begin{figure}[!htbp]
\centering
\includegraphics[width=\textwidth]{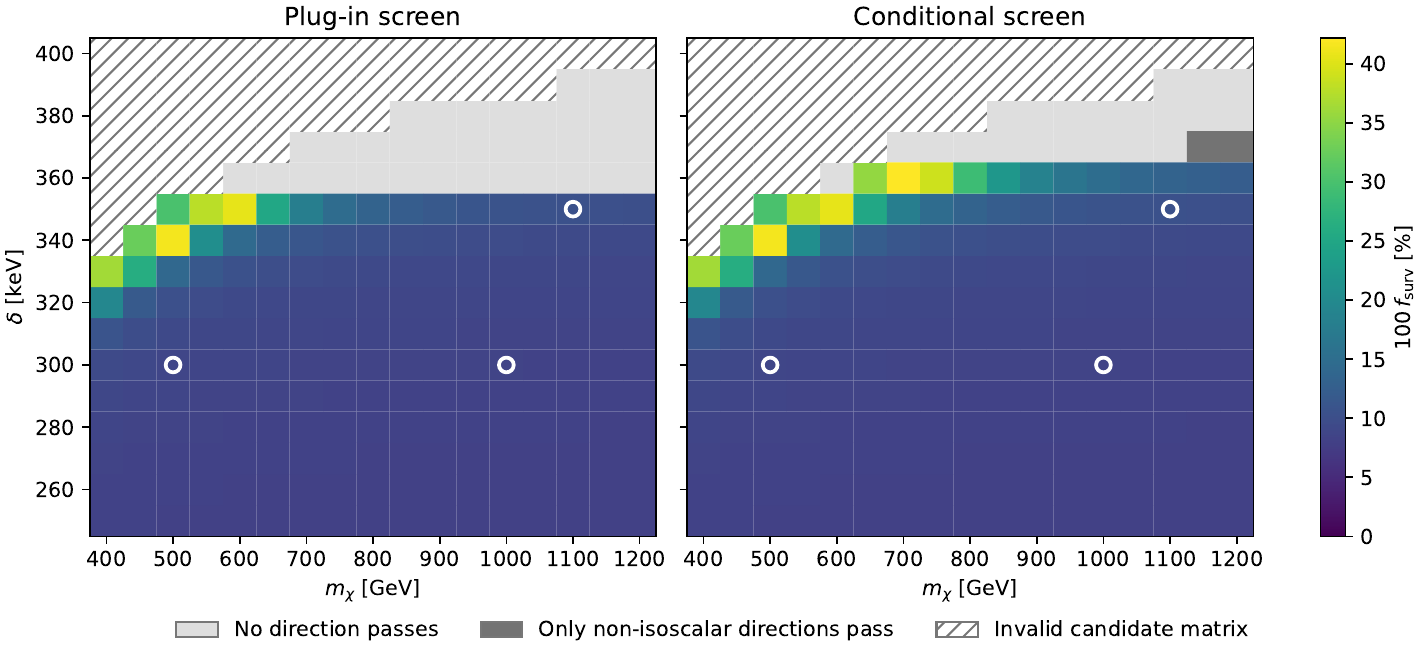}
\caption{Surviving tungsten rate fraction \(f_{\rm surv}=R_{\min}/R_{\rm iso}\) (percent) on the SHM mass--splitting grid at fixed common Helm response. The left panel uses the plug-in screen and the right panel the count-only conditional screen. Open white circles mark the benchmarks of Table~\ref{tab:benchmarks}. Light gray means no coupling direction passes the screen. Dark gray means the isoscalar reference fails even though other coupling directions pass; this case occurs only in the conditional panel. Hatching marks a candidate-window response matrix that is rank deficient (zero or single-isotope support), so the calculation requiring a positive-definite candidate matrix does not report a fraction. All three markings denote undefined fractions, not zero tungsten rates.}
\label{fig:shm-grid}
\end{figure}

Figure~\ref{fig:shm-grid} shows defined values of \(f_{\rm surv}\) at 184 points for the plug-in screen (8.1--41.5\%) and at 196 points for the conditional screen (8.1--42.2\%). The minima coincide wherever both fractions are defined; the conditional screen adds 12 defined points, all at \(\delta=360\,\mathrm{keV}\). At \(\delta=300\,\mathrm{keV}\), the fraction spans 8.4--9.5\% across the scanned masses for either screen. By \(\delta=330\,\mathrm{keV}\), it already reaches 36.4\% at some masses, while the defined values on that same row extend down to 8.9\%. Thus the rise toward 40\% at larger splittings occurs in part of the grid, not along a universal transition at a single splitting. For most defined points (173 of 184 for the plug-in screen and 178 of 196 for the conditional screen), the surviving fraction lies between 5\% and 15\%. The other defined points reach up to about 42\%. These are counts on the chosen grid, not coverage fractions in continuous parameter space. Increasing the number of energy-integration points from 12,001 to 24,001 leaves all grid classifications unchanged and changes the defined fractions by less than \(4\times10^{-7}\) in absolute fraction units. For the generalized eigenvalue calculation we treat the candidate matrix as numerically rank deficient if its largest eigenvalue is nonpositive or if \(\lambda_{\min}\le10^{-12}\lambda_{\max}\). In this grid, the invalid class contains 47 points with no candidate-window support and six with support from only one Xe isotope, independent of the screen. In the single-isotope common-Helm case the candidate response vanishes along its cancellation direction but can be nonzero elsewhere. We omit the entire rank-deficient point from this positive-definite scan rather than using a pseudoinverse or assigning zero tungsten rate; we do not claim that all its coupling directions are kinematically forbidden.

\FloatBarrier

\FloatBarrier
\subsection{Sensitivity to the SHM speed parameters}\label{sec:halo-parameters}

At each of the three benchmarks, we independently vary $v_0\in\{218,238,258\}$, $v_{\rm esc}\in\{524,544,564\}$, and $v_{\rm lab}\in\{235,250,265\}\,\mathrm{km/s}$, forming 27 combinations centered on the baseline. These values are a deterministic stress test, not estimates of astrophysical errors, a covariance prescription, or a probability distribution. For each combination we recompute all three rate matrices and both screens, holding the windows, digitized LZ ROI acceptance, and prescribed sideband efficiency fixed. We test both Xe responses with common Helm and the illustrative $\pm1\%$ neutron-radius shifts in W, without repeating the 27-combination scan with HFB14. The central baseline is recovered by the new implementation; increasing the true-energy grids from 12,001 to 24,001 points does not change any classification and changes the defined values of $f_{\rm surv}$ by at most $9.86\times10^{-8}$ in absolute fraction units.

At the central benchmark the fraction is defined at every sampled halo combination for all tested responses and both screens. The $+1\%$ W example gives 92.89--97.55\% with common-Helm Xe and 0.432--0.474\% with shell-model Xe under either screen. At $1100\,\mathrm{GeV}$ and $350\,\mathrm{keV}$, the plug-in screen leaves no allowed direction in 9 of 27 combinations with common-Helm Xe; with shell-model Xe every combination has an allowed direction, but the isoscalar reference fails in 19 of 27. The respective counts are 3 and 3 under the conditional screen. There are no invalid candidate matrices in this parameter scan. Thus halo changes can affect whether the comparison is defined even when the contrast between Xe models persists at the central benchmark. The ranges are extrema on this finite set, not confidence intervals or bounds for all halos.

In both tested halo models the unmasked rate ratio has a dip near \(r=-0.67\). This is consistent with destructive proton--neutron interference for W in the common-Helm model. The depth in the allowed region is quantitatively model-dependent. A small LZ candidate-window response can make R large without implying a higher tungsten rate at fixed microscopic coupling. At the central benchmark with common Helm for both targets, the Gaia-to-SHM factors are 7.24 for $R_{\min}$ (each halo at its own optimum) and 6.02 for $R_{\rm iso}$ (a fixed direction). These factors do not test the W-model contrast with HFB14 for this halo. Neither those large ratios nor \(f_{\rm surv}\) establish that the Gaia-informed proxy enhances the absolute tungsten yield. In \(f_{\rm surv}\), a common multiplicative change in the candidate-window response cancels for a fixed pair of coupling directions; differential changes in that response between the isoscalar and minimizing directions need not cancel, and the allowed set may also change. The steep green feature near \(r=-0.66\) is in the continuous, unmasked ratio; the whole Gaia branch fails the screen, so the feature is not produced by masking.

\textbf{Kinematic interpretation and width of the interference dip.} At fixed target mass and recoil energy, increasing \(\delta\) increases the minimum incident speed for endothermic scattering. This can change the relative weighting of xenon and tungsten isotopes and of the two xenon windows as the integrals become more sensitive to the high-speed tail. At some masses the surviving fraction rises near the upper boundary of the region where it is defined, but the scan does not isolate the cause. That boundary depends on both the candidate-window response and the sideband screen and should not be identified with a single kinematic threshold. The grid measures the depth of the allowed minimum, not the width of the dip in \(r\). Appendix~\ref{app:w-diagnostic} gives a threshold-defined width for one stress test at a single benchmark.

\textbf{Sensitivity to the nuclear response.} The mass--splitting grid holds the response fixed. In the common-Helm approximation, the amplitude of an individual isotope can cancel at \(r=-Z/(A-Z)\), but the minimum of the LZ-normalized tungsten rate depends on the isotope mixtures and responses of both targets and need not coincide with any individual cancellation point. For example, $^{184}$W alone cancels at $-74/110\simeq-0.673$ in the common-form-factor limit, illustrating the isotope-mixture mechanism of Feng et al.~\cite{Feng2011}. This is not directly comparable to the intrinsic HFB14 optimum, which minimizes the recoil-integrated rate of natural W with separate proton and neutron form factors. In separate benchmark stress tests, we held both Xe windows fixed and used \(Zc_pF_p(q)+(A-Z)c_nF_n(q)\) for each W isotope. We increased both Helm diffraction radii by 5\% or varied the neutron radius alone by \(\pm1\%\) and \(\pm5\%\), holding the surface thickness fixed. We recomputed the isoscalar count and allowed minimum for each variant. At the three SHM benchmarks, the shared increase leaves \(f_{\rm surv}\) at about 8--10\%. The neutron-only shifts of \(-1\%\) and \(+1\%\) give about 56--72\% and 95--99\%, respectively; the \(-5\%\) and \(+5\%\) shifts give about 80--86\% and 96--99\%, respectively. The two screens agree at these benchmarks; Appendix~\ref{app:nuclear-check} independently checks the \(\pm1\%\) cases and shows how the minima move. Differential changes can make the single-isotope cancellation direction momentum dependent and change the location and depth of the normalized minimum. These variations are illustrative stress tests, not calibrated nuclear responses or uncertainty bounds~\cite{Hoferichter2019}. The near-order-of-magnitude suppression is not robust to the differential perturbations tested here; its size for physical tungsten is not established. A detector-level assessment of the surviving fractions requires calibrated proton and neutron nuclear responses.

\FloatBarrier
\FloatBarrier
\section{Numerical checks of the central benchmarks}
\label{app:table1-replay}

We checked the tabulated minima and fixed-coupling comparisons
using the integrated response matrices. This check does not
recompute the recoil integrals. In a separate local replay,
we recomputed the central matrices from the exact inputs used
in the analysis and checked them against the archived matrices.
This agreement establishes numerical consistency for those
inputs, not independent access to them.

\section*{Acknowledgments}

I am deeply grateful to Dr. Yasaman Farzan for her invaluable guidance, constructive discussions, and encouragement throughout the course of this project. Her insights greatly improved the quality of this work.

\end{document}